\pdfoutput=1
\documentclass[preprint,12pt]{elsarticle}

\usepackage[utf8]{inputenc}
\usepackage{textcomp}

\usepackage{amssymb}
\usepackage{amsmath}
\usepackage[version=4]{mhchem}
\usepackage{siunitx}
\usepackage{longtable,tabularx}
\usepackage{booktabs}

\usepackage[section]{algorithm}
\usepackage[noend]{algpseudocode}

\usepackage{graphicx}
\usepackage{subfig}
\usepackage{caption}
\usepackage{physics}
\usepackage{amsmath}
\usepackage{tikz}
\usepackage{mathdots}
\usepackage{yhmath}
\usepackage{cancel}
\usepackage{color}
\usepackage{siunitx}
\usepackage{array}
\usepackage{multirow}
\usepackage{amssymb}
\usepackage{gensymb}
\usepackage{tabularx}
\usepackage{extarrows}
\usepackage{booktabs}
\usetikzlibrary{fadings}
\usetikzlibrary{patterns}
\usetikzlibrary{shadows.blur}
\usetikzlibrary{shapes}

\usepackage{cleveref}

\usepackage{tikz}
\usetikzlibrary{calc}

\usepackage{pgfplots}
\pgfplotsset{compat=1.18}
\usepgfplotslibrary{colorbrewer,groupplots,fillbetween}

\makeatletter
\g@addto@macro\bfseries{\boldmath}
\makeatother

\usepackage{fvextra}
\fvset{
  breaklines=true,
  breakanywhere=true,
  obeytabs=true,
  tabsize=2
}

\usepackage{xcolor}
\usepackage{float}
\usepackage{newfloat}
\DeclareFloatingEnvironment[fileext=lol,placement=tbp,name=Listing]{listing}
\input{listing-style}
\DefineVerbatimEnvironment{MintedVerbatim}{Verbatim}{fontsize=\footnotesize, frame=lines, framesep=2mm, rulecolor=\color{black!35}, backgroundcolor=black!3, numbers=left, numbersep=6pt, breaklines, breakanywhere=true}
\renewcommand{\theFancyVerbLine}{\textcolor{black!45}{\tiny\arabic{FancyVerbLine}}}
\SetupFloatingEnvironment{listing}{name=Listing}
\usepackage{acro}
\DeclareAcronym{dsem}{ long={discontinuous spectral element method},                             short=DSEM}
\DeclareAcronym{fr}{   long={flux reconstruction},                                               short=FR  }
\DeclareAcronym{ns}{   long={Navier--Stokes},                                                    short=NS  }
\DeclareAcronym{cfl}{  long={Courant--Friedrichs--Lewy},                                         short=CFL }
\DeclareAcronym{rk}{   long={Runge--Kutta},                                                      short=RK  }
\DeclareAcronym{erk}{  long={explicit Runge--Kutta},                                             short=RK  }
\DeclareAcronym{rhs}{  long={right--hand--side},                                                 short=RHS }
\DeclareAcronym{dof}{  long={degrees--of--freedom},                                              short=DoF }
\DeclareAcronym{rk45}{ long={adaptive low-storage $4^{th}$ order accurate 5 stages Runge--Kutta},short=RK45}
\DeclareAcronym{rk4}{  long={low-storage $4^{th}$ order accurate Runge--Kutta},                  short=RK4 }
\DeclareAcronym{cfd}{  long={computational fluid dynamics},                                      short=CFD }
\DeclareAcronym{dns}{  long={direct numerical simulation},                                       short=DNS }
\DeclareAcronym{pde}{  long={partial differential equations},                                    short=PDEs}

\DeclareAcronym{hpc}{  long={High--performance computing},                                       short=HPC }
\DeclareAcronym{mpi}{  long={Message Passing Interface},                                         short=MPI }
\DeclareAcronym{cpu}{  long={central processing unit},                                           short=CPU }
\DeclareAcronym{p2p}{  long={point--to-point},                                                   short=P2P }
\DeclareAcronym{dag}{  long={directed acyclic graph},                                            short=DAG}

\DeclareAcronym{vdiff}{  long={vertex-based diffusion},                                    short=V-diff}
\DeclareAcronym{fdiff}{  long={face-based diffusion},                                      short=F-diff}
\DeclareAcronym{fsmooth}{  long={face-based smoothing},                                    short=F-smooth}

\journal{Computer Physics Communications}

\begin{document}

\begin{frontmatter}

\title{Online Load Balancing of High-Order Mixed-element Simulations on Heterogeneous Architectures}

\author[tamu]{Sambit Mishra\corref{cor1}}
\ead{sambit98@tamu.edu}

\author[imperial]{Semih Akkurt\fnref{fnsemih}}
\ead{sakkurt@nvidia.com}

\author[tamu]{Freddie Witherden}
\ead{fdw@tamu.edu}

\cortext[cor1]{Corresponding author.}

\affiliation[tamu]{%
  organization={Department of Ocean Engineering, Texas A\&M University},
  city={College Station},
  postcode={77843},
  state={TX},
  country={USA}
}

\affiliation[imperial]{%
  organization={Imperial College London},
  city={London},
  country={UK}
}

\fntext[fnsemih]{Current affiliation: NVIDIA, London, UK.}

\begin{abstract}
We present an online load balancing method for heterogeneous high-order flux reconstruction simulations on mixed unstructured meshes. 
The method infers cost imbalance from MPI wait-time statistics to derive a target load distribution.
These targets are achieved through a diffusion procedure that incrementally relocates elements across ranks.
The approach is integrated into the open-source compressible Navier--Stokes solver PyFR and evaluated for simulating flow around a circular cylinder at $Re = 3900$ in heterogeneous hardware configurations.
Within ten load balancing steps, and without any \emph{a priori} knowledge of element cost or device capability, online load balancing converges on a partitioning that outperforms a hand-tuned, bandwidth-weighted partitioning by between $1.25\times$ and $1.4\times$ on every configuration tested (CPU + GPU, Mixed-GPU and superchip setups). %
The strategy also delivers higher and more consistent performance than the graph-based partitioners METIS and SCOTCH.
\end{abstract}


\end{frontmatter}

\section{Introduction}
\label{sec:intro}

Scale-resolving simulations represent a grand challenge problem of the computational aerosciences, and have the potential to reduce reliance on costly wind tunnel testing \citep{Slotnick2014}.
Compared with Reynolds-averaged approaches, however, the computational effort they demand is greater by orders of magnitude.
The direct numerical simulation of flow over an MTU-T161 low-pressure turbine blade at a Reynolds number of \num{200000} reported in \citet{Vincent2016} is representative, requiring a fifth-order accurate discretization with in excess of 11 billion degrees of freedom per equation and more than 5000 NVIDIA K20X GPUs.

In order to operate at this scale the computational domain is decomposed into partitions which communicate with one another in a distributed memory fashion, typically by means of the \ac{mpi} standard \citep{mpi41}.
For discontinuous Galerkin and \ac{fr} schemes, as implemented in solvers such as PyFR \citep{Witherden2014}, MFEM \citep{Anderson2021} and Nektar++ \citep{Cantwell2015}, this decomposition proceeds by treating the mesh as a graph, with vertices representing elements and edges representing the interfaces across which numerical fluxes are exchanged.
Vertices are weighted according to the computational cost of an element and edges according to the volume of data an interface induces, and a partitioning is then sought which balances the total vertex weight assigned to each partition while minimizing the weight of the cut edges.
Multilevel graph partitioners such as METIS \citep{Karypis1998} and SCOTCH \citep{Chevalier2008} are widely used implementations of this approach.
Graph-free alternatives, exemplified by Zoltan \citep{Boman2012}, instead exploit geometric information, trading detailed adjacency awareness for scalability and simplicity.
Both families require the weights to be supplied \emph{a priori}.

The determination of appropriate weights is not straightforward.
Real-world geometries are seldom meshed with a single element type: a prismatic boundary layer paired with a tetrahedral far field is a common arrangement, and hexahedra and pyramids are frequently present as well.
The relative cost of these element types is a function of the polynomial order, the choice of solution and flux points, and the use of anti-aliasing, among other parameters \citep{Witherden2015}.
It is also a function of the hardware, and a second difficulty arises here: clusters are becoming increasingly heterogeneous.
Machines combining CPUs with GPUs are now routine, and composable and cloud infrastructures such as FASTER \citep{Mishra2023} and Jetstream2 \citep{Hancock2021} go further still, permitting CPUs and GPUs to be assembled \emph{\`a la carte}.
At the same time, procurement is increasingly driven by machine learning workloads, whose training and inference phases favor different accelerators, with the result that a single facility may host several generations and classes of GPU.
A consequence is that an appropriate weight can depend on the partition an element is assigned to, and hence on the device that partition is mapped onto.
A static cost model determined before the simulation begins cannot express this dependency, and its effectiveness degrades further when rank performance varies during execution.

This motivates automatic load balancing, in which the cost model is inferred from measurements taken at runtime rather than assumed beforehand, and the partitioning is adjusted accordingly during execution.
The benefits of such an approach extend beyond mixed-element meshes on heterogeneous hardware.
A solver able to repartition itself at runtime can also accommodate the addition and removal of ranks during a simulation, permitting a job to expand into otherwise idle capacity and to contract when that capacity is reclaimed.
This is of practical value on facilities whose schedulers employ backfilling to fill gaps in the job queue, such as SLURM \citep{Yoo2003}.
Here, elasticity offers a route to improved utilization.
It is also a prerequisite for mixed- and adaptive-$p$ discretizations, where the cost of an element varies as the simulation evolves.

In distributed solvers, cost metrics must remain meaningful under computation-communication overlap.
Common choices for runtime cost evaluation include wall-time per step, kernel profiles, and communication and progress metrics, aggregated over a sampling window.
For solver implementations based on task-graphs that use persistent non-blocking \ac{p2p} communication, wait-related measurements at communication completion provide one such metric because they record how long each rank sits idle until a neighboring rank completes its side of an exchange while remaining compatible with overlapped communication.
Such measurements are practical for diagnosing inter-rank imbalance in mixed-element simulations \citep{Witherden2025}.
Diffusion methods migrate elements locally across neighboring partitions --- which effectively translates to transferring load across ranks --- making them attractive when only neighbor-rank communication is desirable \citep{Hu1999,Horton1993}.

Application-integrated online methods have been explored in related settings.
In high-order \ac{fr}, \citet{Wang2020FR} coupled dynamic repartitioning to polynomial-adaptation through ParMETIS \citep{Padua2011}, while \citet{Samfass2020} used \ac{mpi} wait-time measurements to trigger reactive task offloading.
However, the former delegates redistribution to a graph-based repartitioner with a static dependency on \ac{dof} evaluations per high-order element, whereas the latter migrates temporary work rather than persistently repartitioning a fixed mesh.
Hence, there remains a need for an online method that persistently repartitions a fixed mixed-element mesh using runtime measurements that remain valid under overlapped task-graph execution on mixtures of CPUs and GPUs.

This work develops an online, distributed, diffusion-based repartitioning strategy driven by observed \ac{mpi} wait-time statistics at runtime.
The method combines a wait-time-based cost model with local diffusion-based element relocation across rank interfaces.
The method is implemented in PyFR, an open-source flow solver based on \ac{fr} and designed for high-order unstructured discretizations on streaming architectures \citep{Witherden2014}.
We assess the approach using a high-order mixed-element simulation of flow past a circular cylinder at $Re = 3900$ on heterogeneous cluster configurations.

The remainder of this paper is organized as follows.
\Cref{sec:background} summarizes the execution model and abstractions required by solvers amenable to diffusion-style repartitioning.
\Cref{sec:baseline} describes the solver framework and the cylinder test case.
\Cref{sec:offline} presents the offline diffusion-based repartitioner and its application to the mesh setup for the cylinder test case.
\Cref{sec:online} derives the online wait-time-based cost model and evaluates it on heterogeneous GPU+CPU and mixed-GPU configurations.
\Cref{sec:discussion} discusses the results, and \Cref{sec:conclusion} concludes the paper.

\section{Background}
\label{sec:background}
We consider a system of conservation laws posed on spatial domain $\Omega \subset \mathbb{R}^d$ in conservative form:
\begin{equation}
  \frac{\partial u_{\alpha}(\mathbf{x},t)}{\partial t} + \nabla \cdot \mathbf{f}_{\alpha}(\mathbf{u})(\mathbf{x},t) = 0,
  \label{eq:gov}
\end{equation}
where $u_{\alpha}(\mathbf{x},t)$ are conserved field variables for $\alpha \in \{1,\ldots,n_{\alpha}\}$, and $\mathbf{f}_{\alpha}(\mathbf{u})(\mathbf{x},t)$ denotes the associated flux. 

\subsection{Space discretization and partitioning}

The domain is discretized into a mesh $\tilde{\Omega}$ of $N_e$ non-overlapping conforming elements $\{\Omega_e\}_{e=1}^{N_e}$ such that
\begin{equation} 
    \mathbf{\Omega} = \bigcup_{e=1}^{N_e} \mathbf{\Omega}_{e}, \qquad \bigcap_{e=1}^{N_e}\mathbf{\Omega}_{e} = \varnothing. 
    \label{eq:discretisation} 
\end{equation}
For the conservative discretizations of interest here, coupling between elements is mediated by numerical fluxes on shared interfaces rather than by one-shot communication over the entire domain. 
Accordingly, the semi-discrete operator is assembled as the discrete divergence of element-local volume fluxes together with numerical fluxes exchanged only across neighboring interfaces.
Discretizing \cref{eq:gov}, we obtain a semi-discrete system of ordinary differential equations of the form
\begin{equation}
  \frac{\mathrm{d}u_{e\alpha}(t)}{\mathrm{d}t} = \mathcal{R}_{e\alpha}(\mathbf{u})(t),
\label{eq:semi_discrete}
\end{equation}
where $u_{e\alpha}(t)$ denotes the discrete representation of the conserved variable $u_{\alpha}$ on element $e$.
For each element $e$ in the mesh $u_{e\alpha}(t)\in\mathbb{R}^{N_V}$ collects the $N_V$ solution degrees of freedom associated with each field component $\alpha$ on that element.
Here, $\mathcal{R}_{e\alpha}(\mathbf{u})$ denotes the semi-discrete conservative residual obtained from the discrete divergence of physical fluxes within element $e$ together with numerical fluxes on $\partial\Omega_e$.
This may be nodal values at solution points, modal coefficients, or an equivalent representation depending on the chosen discretization. %
Considering each element stores $N_V$ solution parameters for each of $n_{\alpha}$ field variables, the mesh captures $N_e N_V n_{\alpha}$ \ac{dof}.

Let $\mathbf{u}(t) = \{u_{e\alpha}(t)\}$ denote the vector collecting all \ac{dof}.
We write the semi-discrete conservative residual in element-local form as
\begin{equation}
    \mathcal{R}(\mathbf{u}) = \bigl[ \mathcal{R}_1(\mathbf{u}), \ldots, \mathcal{R}_{N_e}(\mathbf{u}) \bigr]^{\mathsf{T}},
    \qquad
    \mathcal{R}_e(\mathbf{u}) = \bigl[ \mathcal{R}_{e1}(\mathbf{u}), \ldots, \mathcal{R}_{e n_\alpha}(\mathbf{u}) \bigr]^{\mathsf{T}}.
  \label{eq:residual_decomp}
\end{equation}
Here, $\mathcal{R}_e(\mathbf{u})$ collects the discrete divergence of element-local volume fluxes together with numerical flux contributions on $\partial\Omega_e$.
Inter-element coupling is therefore restricted to neighboring elements only, through their common interfaces on $\partial\Omega_e$.

\begin{figure}[!htbp]
  \centering
  \resizebox{\linewidth}{!}{\input{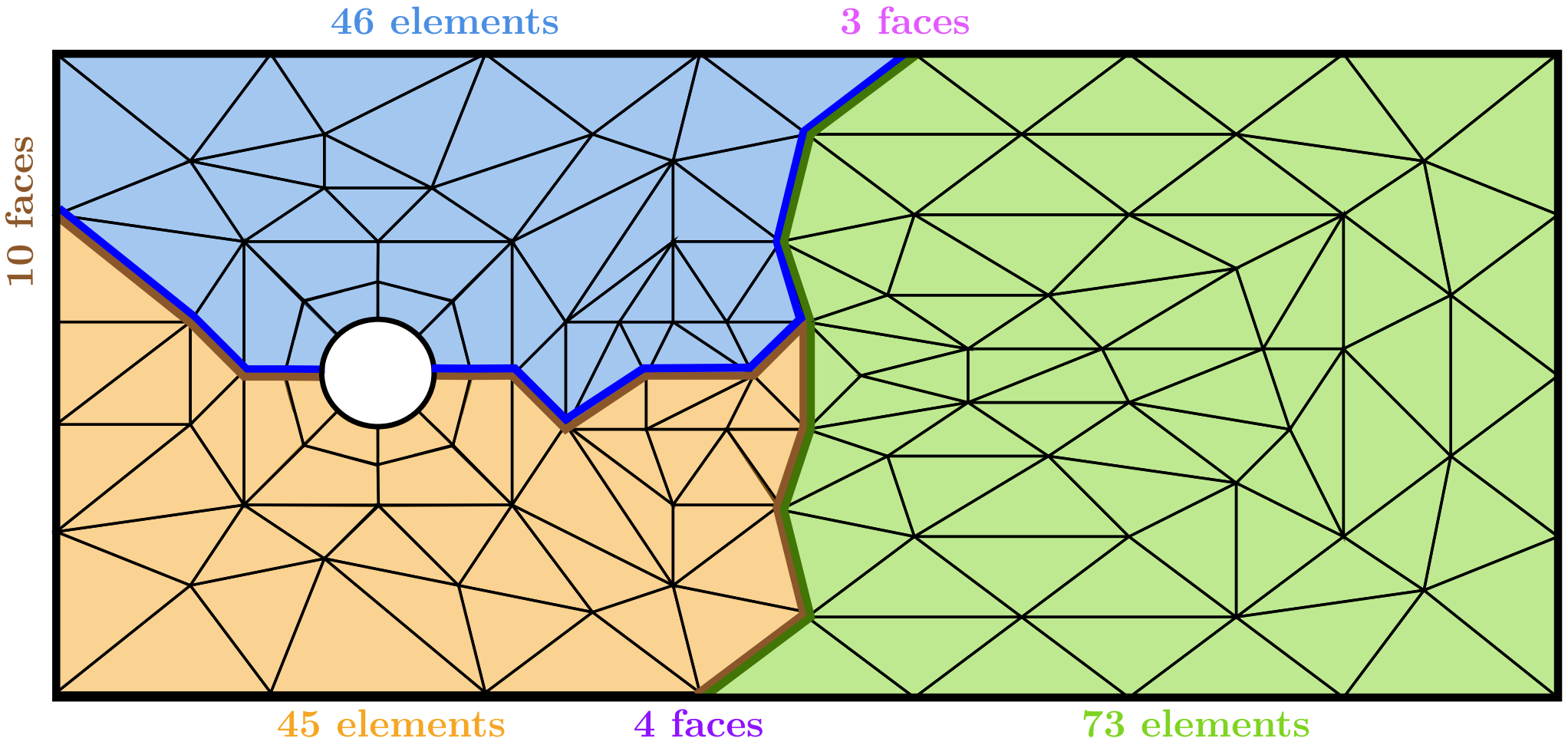}}
  \caption{\label{fig:partitioning} A mesh partitioning with $N_r = 3$ partitions. }
\end{figure}

In a distributed-memory setting the mesh $\tilde{\Omega}$ is decomposed to form a partitioning ($\pi$) of partitions $\{\tilde{\Omega}^{i}\}$ such that 
\begin{equation} 
    \bigcup_i \tilde{\Omega}^{i}(\pi) = \tilde{\Omega} \qquad \bigcap_{i=1}^{N_r}\tilde{\Omega}^{i}(\pi) = \varnothing. 
    \label{eq:decomposition} 
\end{equation}
over a set of \ac{mpi} ranks $\{1,\ldots,N_r\}$.
For neighboring ranks $i$ and $j$, we denote their common inter-partition interface by $\Gamma_{ij}(\pi)=\partial\tilde{\Omega}^i(\pi)\cap\partial\tilde{\Omega}^j(\pi)$, and refer to the data exchanges required to evaluate interface fluxes on $\Gamma_{ij}(\pi)$ as halo exchange.
A three-rank partitioning of a mixed-element mesh is illustrated in \cref{fig:partitioning}.

\subsection{Time discretization and task-graphs}

A discrete advancement of \cref{eq:semi_discrete} from $t^n$ to $t^{n+1}=t^n+\Delta t$ may be performed implicitly or explicitly using a scheme that repeatedly evaluates the semi-discrete conservative residual operator $\mathcal{R}$; we call this a \acf{rhs} evaluation.
In the case of \ac{erk} schemes, each step comprises of $s$ \ac{rhs} evaluations with intermediate states $\{\mathbf{u}^{(k)}\}_{k=1}^{s}$ and residual evaluations of the form
\begin{equation}
  \mathbf{u}^{(k)} = \mathbf{u}^n + \Delta t \sum_{j=1}^{k-1} a_{kj}\,\mathcal{R}\!\left(\mathbf{u}^{(j)}\right),
  \qquad
  \mathbf{u}^{n+1} = \mathbf{u}^n + \Delta t \sum_{k=1}^{s} b_{k}\,\mathcal{R}\!\left(\mathbf{u}^{(k)}\right),
  \label{eq:rk_generic}
\end{equation}
with coefficients $\{a_{kj}, b_k\}$ determined by the chosen method \cite{Kennedy2000}.

In practice, an \ac{rhs} evaluation is realized as a fixed sequence of computational kernels with explicit data dependencies that recur across time steps and stages.
Here, a kernel denotes an atomic computational step --- such as element-local operations, local transformations, inter-element send/receive operations --- that maps one or more input arrays to one or more output arrays with explicit data dependencies.
These dependencies induce a partial order: if kernel $B$ consumes data produced by kernel $A$, then $A$ must complete before $B$ can begin.
An \ac{rhs} evaluation can thus be represented as a \ac{dag} $G=(V,E)$ in which vertices $V$ correspond to kernels and directed edges $E$ encode data dependencies between kernels \citep{Akkurt2022}.
For element-local discretizations, if a time-integration step comprises $s$ stages, and each \ac{rhs} evaluation is organized into $N_g$ task graphs targeting well defined milestones, then each step executes the same collection of graphs $s N_g$ times, differing only in the numerical values of the state.
The explicit dependency structure of task graphs allows kernels that are independent to execute concurrently without violating correctness \citep{Witherden2025}.
It also allows a runtime to submit and track a dependency-respecting schedule at graph granularity rather than orchestrating one call per kernel \citep{Witherden2025}.

\begin{figure}[!htbp]
  \centering
  \input{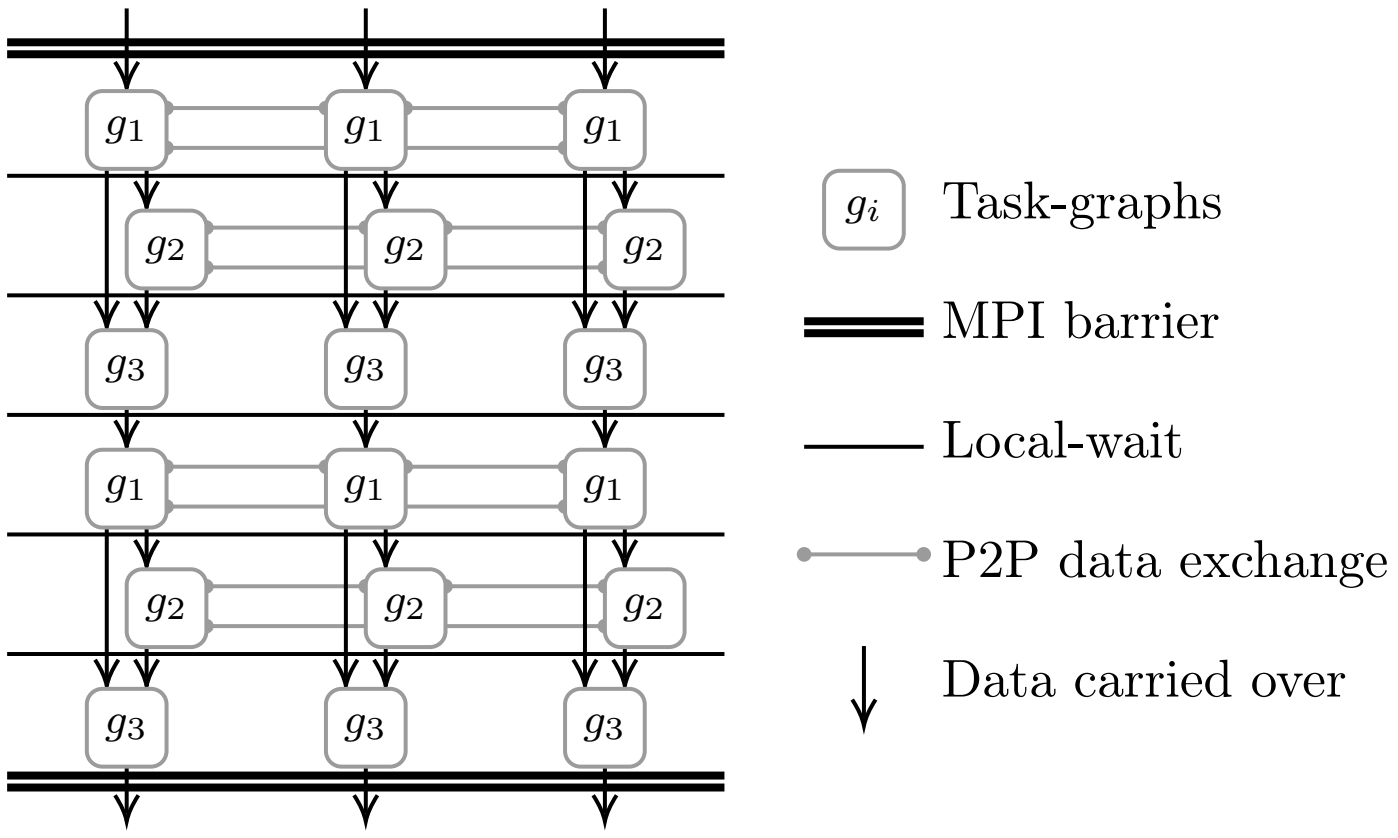}
  \caption{\label{fig:graphs-ranks}
    One time-step evaluation with $s=2$ and $N_g=3$ run across three ranks following notations from \cref{fig:partitioning}.
    Here, kernels within the first two task graphs perform intra-element computation and inter-element interface communication, while kernels in $g_3$ only perform intra-element computations.
    An \ac{mpi} barrier may be placed before a solution postprocessing step, if any.
  }
\end{figure}

\begin{figure}[!htbp]
  \centering
  \resizebox{\linewidth}{!}{\input{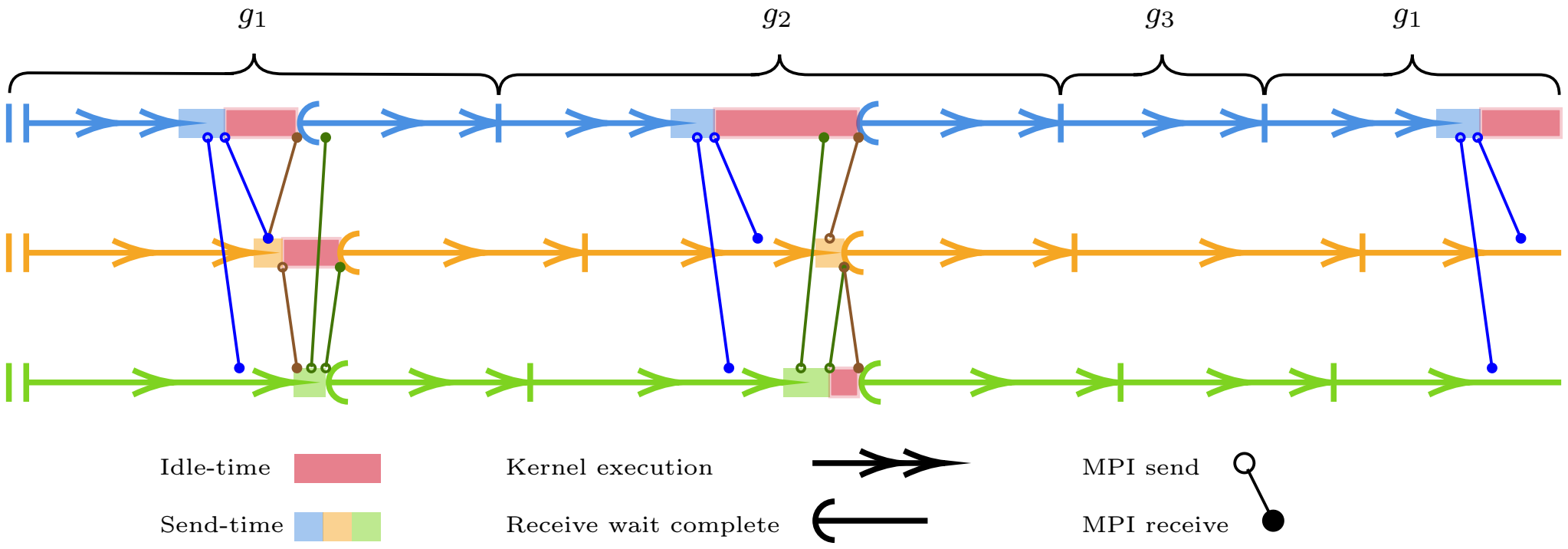}}
  \caption{\label{fig:taskgraph-wait}
    Illustration of one \ac{rhs} evaluation performed on the ranks, following notations from \cref{fig:partitioning,fig:graphs-ranks}.
    Horizontal position represents wall-time.
    The \ac{mpi} send/receive exchange color matches the side color of the corresponding \ac{mpi} interface in \cref{fig:partitioning}, with the apparent slant denoting the time taken to transmit the data.
  }
\end{figure}

When executed across ranks, each rank evaluates the same sequence of task graphs with a backend of device-specific kernel routines, with all backends following the \ac{mpi} standard.
A subset of vertices in $G$ correspond to communication-related actions, including initiating halo exchanges and completing the associated receives required for downstream interface-flux evaluations.
Such exchanges are \ac{p2p} in nature, and can be executed as persistent non-blocking communication between sender and receiver ranks, so communication completion is interleaved with rank-local kernel execution.
Explicit \ac{mpi} barriers may induce idling across all ranks --- when placed towards explicit global synchronization imposed across ranks --- while rank-local idling may be implicitly caused by unmet interface dependencies.
This is depicted in \cref{fig:graphs-ranks}. 
Consequently, communication completion calls appear as idle intervals embedded within task-graph execution; these idle intervals can be associated with the dependent interface exchanges.
To measure this time, we record idle time spent in completion calls over the set of outstanding \ac{p2p} requests as illustrated in \cref{fig:taskgraph-wait}.
This wait-time monitoring machinery is inherent to any solver setup with a task-graph-based execution model applied across multiple ranks, with existing functions enforced by the \ac{mpi} standard.

\section{Implementation: Framework}
\label{sec:baseline}

To demonstrate load balancing, we consider the implementation of the strategy in the flow solver PyFR as our implementation framework. In particular, we solve the \ac{ns} equations to simulate turbulent flow past cylinder in a three-dimensional mesh. The load balancing code was designed by the authors and co-developed with ChatGPT (OpenAI), which was used to complete and debug it. 

\subsection{Governing Equations and Spatial Discretization}
\label{sec:fr-ns-overview}

Consider the compressible \ac{ns} equations in conservative form
\begin{equation}
  \frac{\partial \mathbf{u}}{\partial t} + \nabla\cdot\mathbf{f}^{I}(\mathbf{u})
  = \nabla\cdot\mathbf{f}^{V}(\mathbf{u}, \nabla \mathbf{u})
  \label{eq:ns}
\end{equation}
where $\mathbf{u} = (\rho, \rho \mathbf{v}, E)^{\mathsf{T}}$ and $\mathbf{f}^{I}$ and $\mathbf{f}^{V}$ denote the inviscid and viscous fluxes, respectively. 
The system is closed with the ideal-gas equation of state,
\begin{equation}
  E=\frac{p}{\gamma-1} + \frac{1}{2}\rho|\mathbf{v}|^2.
  \label{eq:state}
\end{equation}
At the semi-discrete level, these fluxes induce a conservative residual operator, with $\mathcal{R}_e(\mathbf{u})$ collecting the discrete divergence of element-local volume fluxes together with numerical fluxes on $\partial\Omega_e$.

The semi-discrete version of \cref{eq:ns} can then be written in element-local form as
\begin{equation}
\frac{\mathrm{d}\mathbf{u}_e(t)}{\mathrm{d}t} = \mathcal{R}_e(\mathbf{u})(t), \qquad e=1,\ldots,N_e,
\label{eq:ns-semidiscrete}
\end{equation}
where $\mathcal{R}_e$ couples element $e$ only to its face-neighbors through interface terms on $\partial\Omega_e$.

Towards spatial discretization of \cref{eq:ns-semidiscrete}, we use the \ac{fr} construction and its viscous extension (see \citet{Huynh2007,Witherden2014} for the full discretization details).
Within each element, the solution is represented at a set of solution points, and interface-coupling terms are evaluated at a set of flux points.
Following \citet{Akkurt2024}, the \ac{fr} discretization of \cref{eq:ns-semidiscrete} is captured by five element-local matrix multiplication kernels --- interpolations from solution-points to flux-points, two gradient applications, and two divergence applications --- and point-wise or interface kernels.
For the \ac{fr} viscous discretization, we use a first-order formulation by introducing a gradient term $\mathbf{q}=\nabla\mathbf{u}$; the viscous terms are then evaluated through corrected gradients and common interface states/fluxes at flux points \citep{Witherden2015,Akkurt2024}.

As outlined by \citet{Akkurt2024}, one \ac{rhs} evaluation towards $\mathcal{R}(\mathbf{u})$ is executed as a fixed sequence of three task graphs $(g_1,g_2,g_3)$.
As an overview, the three task-graphs perform the following actions:
\begin{itemize}
    \item $g_1$ performs solution-point to flux-point interpolation of solution and initiates the halo exchange required to construct common interface solution states;
    \item $g_2$ computes corrected gradients from solution states and fluxes, and initiates the halo exchanges required by the viscous terms at the interface;
    \item $g_3$ completes the interface flux construction and assembles the corrected divergence to obtain $\mathcal{R}(\mathbf{u})$ at solution points.
\end{itemize}

\subsection{Simulation test cases}

\subsubsection{C3900 case}
\label{sec:case-c3900}

\begin{figure}[!htbp]
  \subfloat[View normal to cylinder axis.]{%
    \includegraphics[width=0.49\linewidth]{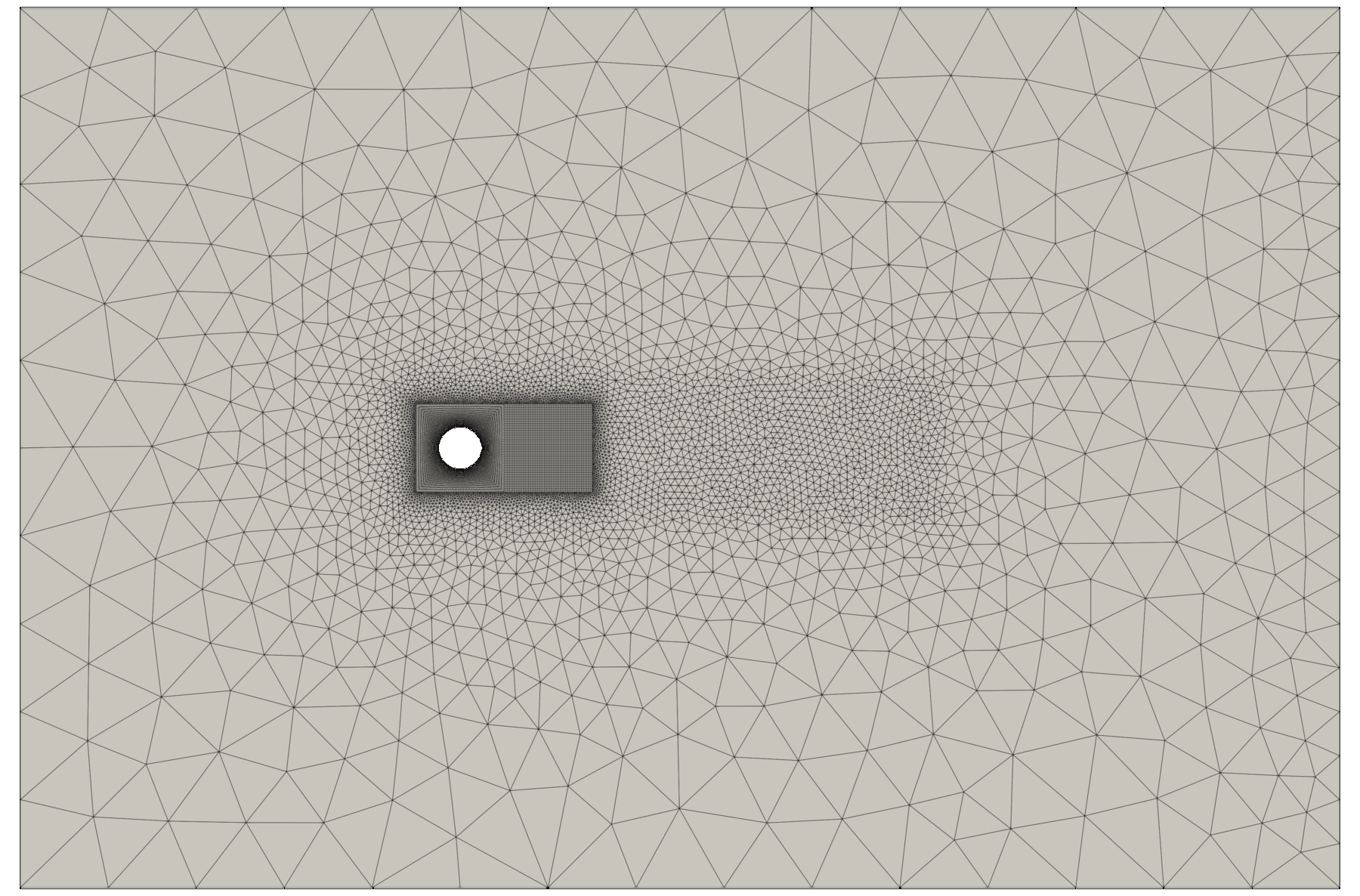}%
  }
  \subfloat[Crinkle-clip along plane through (0,0,1) and normal to (0,-0.2 -0.2)]{%
    \includegraphics[width=0.49\linewidth]{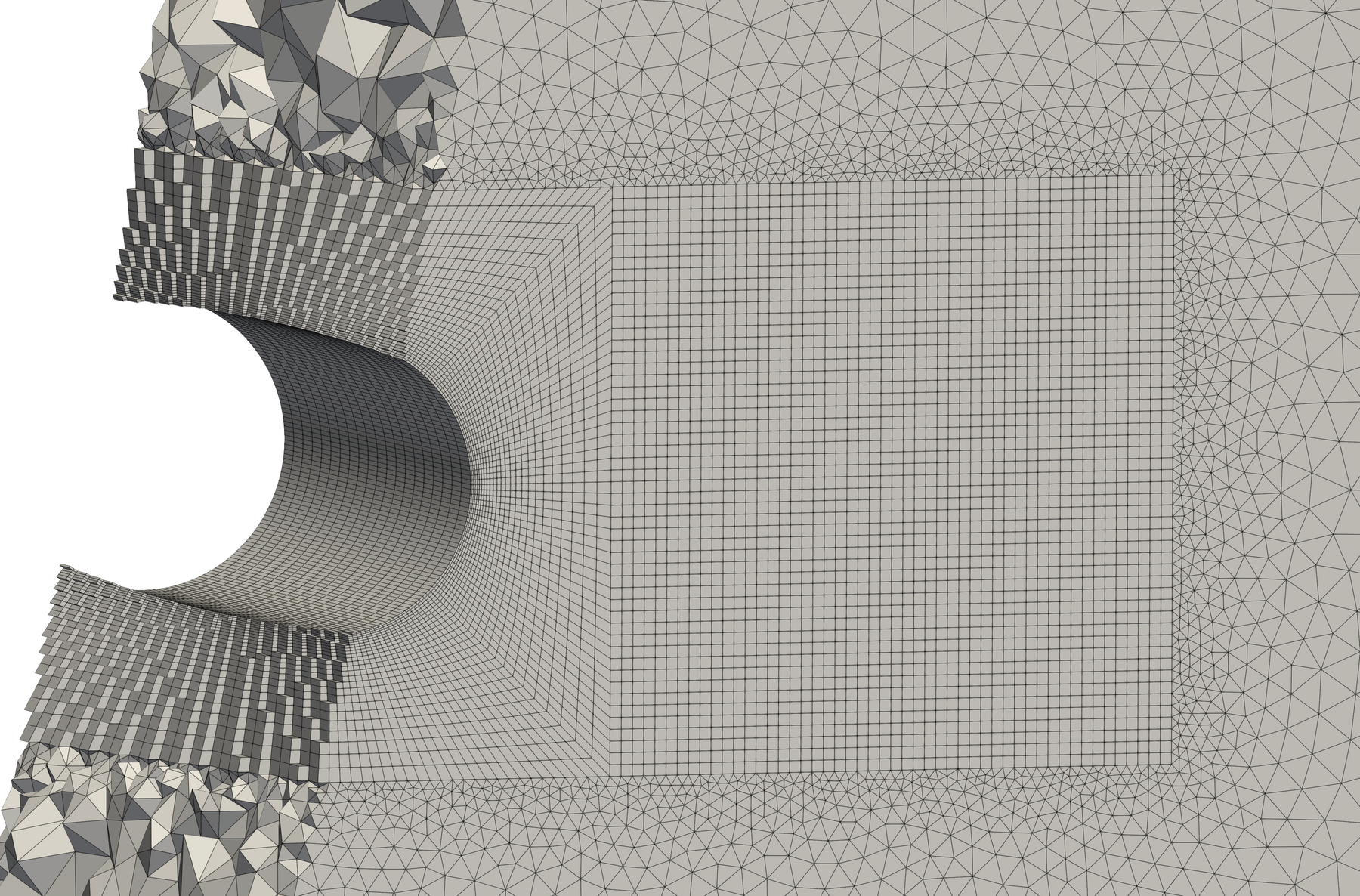}%
  } \\
  \caption{Mesh for the C3900 case \label{fig:c3900-mesh}}
\end{figure}

We run a turbulent flow simulation past a circular cylinder (henceforth called C3900) on PyFR.
The simulation is run at Reynolds number $Re = U_\infty D / \nu = 3900, $ where $D$, $U_\infty$ and $\nu$ denote cylinder diameter, free–stream velocity and kinematic viscosity, respectively. 
The cylinder is centered at the origin, and its axis is normal to the flow direction.
An unstructured mesh was created over the domain $[-10,20] \times [-10,10] \times [0,2]$ towards a simulation at polynomial order 4, closely following \citet{Dzanic2022}.
The resulting mesh has \num{196594} tetrahedra, \num{6000} pyramids and \num{150000} hexahedra. 
An axis-normal view and a crinkle-clip of the mesh are shown in \cref{fig:c3900-mesh}.

\begin{figure}[!htbp]
  \includegraphics[width=0.98\linewidth]{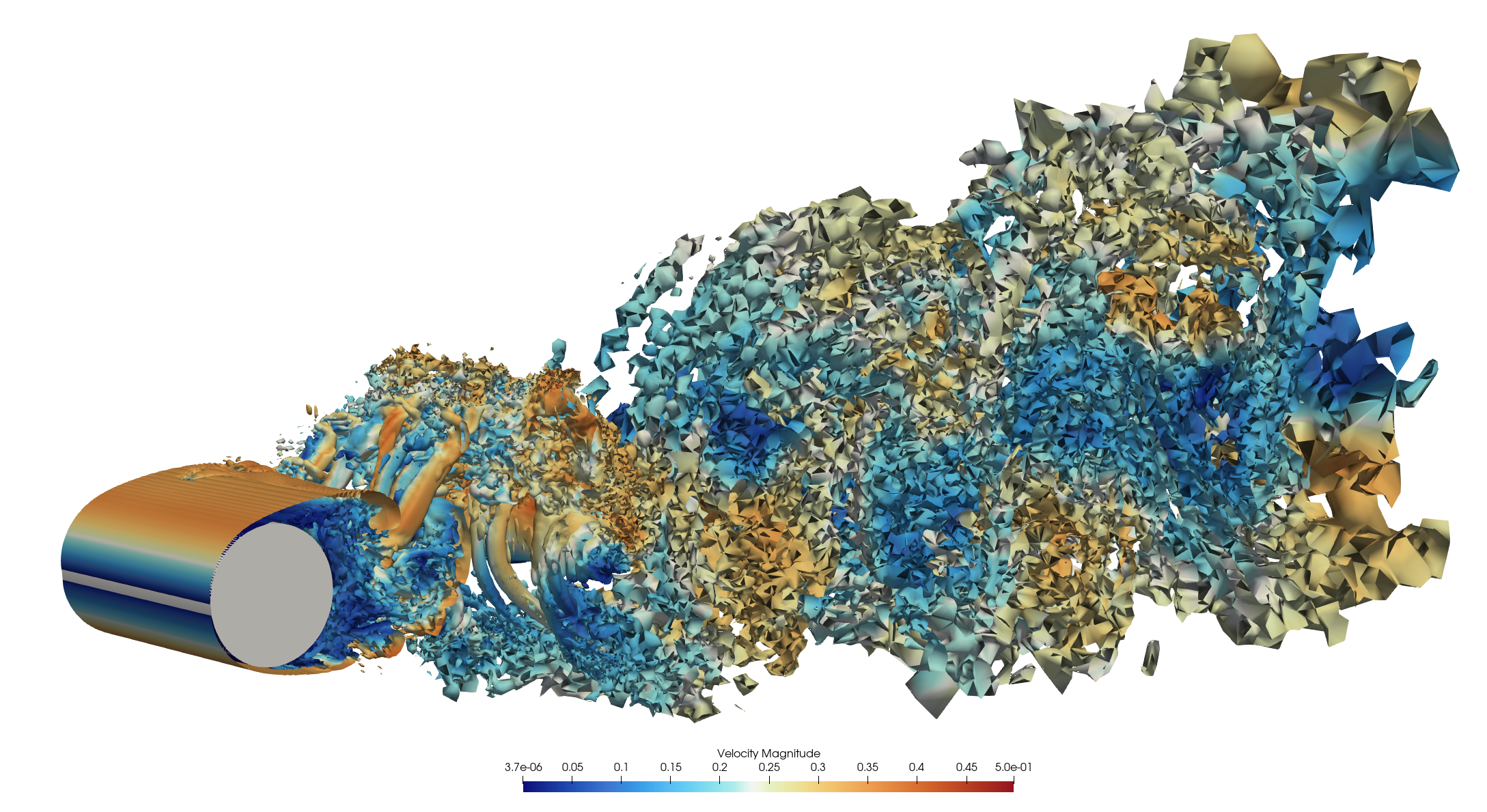}
  \caption{ \label{fig:c3900-qc}
  Instantaneous Q-criterion iso-contours at $Q=1$ coloured by velocity magnitude}
\end{figure}

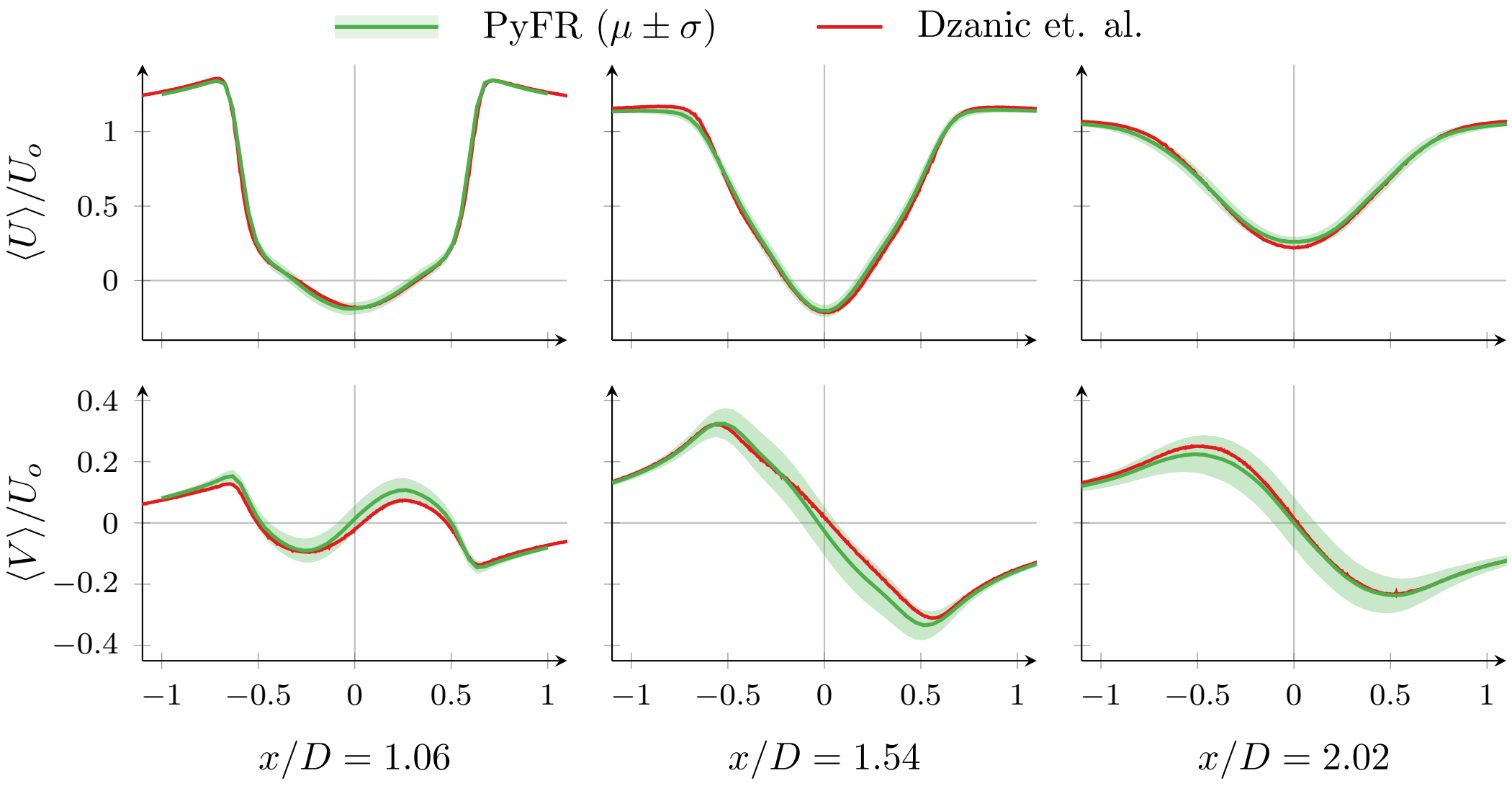
\begin{figure}[!htbp] 
    \centering

\pgfplotsset{c3900legend bandline/.style={legend image code/.code={
            \path[Set1-C, line width=6pt, opacity=0.15] (0cm,0cm) -- (0.95cm,0cm); 
            \draw[Set1-C, line width=1pt              ] (0cm,0cm) -- (0.95cm,0cm); } } }

  \begin{tikzpicture}
    \begin{axis}[hide axis, xmin=0, xmax=1, ymin=0, ymax=1, legend style={draw=none, font=\footnotesize, legend columns=3, /tikz/every even column/.append style={column sep=2em}, }, ]
      \addlegendimage{c3900legend bandline};                                     \addlegendentry{$\ $ PyFR ($\mu\pm\sigma$)}
      \addlegendimage{line width=0.9pt, color=Set1-A};                           \addlegendentry{$\ $ Dzanic et. al.}
    \end{axis}
  \end{tikzpicture}%

    \begin{tikzpicture}
        \begin{groupplot}[group style={group size=3 by 2, 
                                       horizontal sep=1em, vertical sep=1em},
                                       tick label style={font=\scriptsize},
                                       xtick={-1,-0.5,0,0.5,1}, xmin=-1.1, xmax=1.1,
                                       axis line style={-latex}, tick align=outside, legend style={draw=none},
                                       width=0.4\linewidth,  axis x line=bottom, extra x ticks={0}, extra x tick labels={}, extra x tick style={grid=major, tick style={draw=none} },
                                       height=0.3\linewidth, axis y line=left,   extra y ticks={0}, extra y tick labels={}, extra y tick style={grid=major, tick style={draw=none} },
                                       ]
                                                
        \nextgroupplot[ymin=-0.4, ymax=1.45, xticklabels=\empty]

          \addplot[name path=lo1, draw=none] table[x=x, y expr=\thisrow{y}-\thisrow{std}, col sep=comma] {data-c3900-data-simulation-plane_x1p06_u_tavgs.tex};
          \addplot[name path=hi1, draw=none] table[x=x, y expr=\thisrow{y}+\thisrow{std}, col sep=comma] {data-c3900-data-simulation-plane_x1p06_u_tavgs.tex};
          \addplot[fill=Set1-C, fill opacity=0.3, draw=none] fill between[of=lo1 and hi1];
        
          \addplot[line width=0.9pt, Set1-A] table[x=x, y=y, col sep=comma]{data-c3900-data-reference-plane_x1p06-u-Dzanic.tex};
          \addplot[line width=1pt, Set1-C] table[x=x, y=y, col sep=comma]{data-c3900-data-simulation-plane_x1p06_u_tavgs.tex};

        \nextgroupplot[ymin=-0.4, ymax=1.45, xticklabels=\empty,yticklabels=\empty] 
        
          \addplot[name path=lo2, draw=none] table[x=x, y expr=\thisrow{y}-\thisrow{std}, col sep=comma] {data-c3900-data-simulation-plane_x1p54_u_tavgs.tex};
          \addplot[name path=hi2, draw=none] table[x=x, y expr=\thisrow{y}+\thisrow{std}, col sep=comma] {data-c3900-data-simulation-plane_x1p54_u_tavgs.tex};
          \addplot[fill=Set1-C, fill opacity=0.3, draw=none] fill between[of=lo2 and hi2];
          \addplot[line width=0.9pt, Set1-A] table[x=x, y=y, col sep=comma]{data-c3900-data-reference-plane_x1p54-u-Dzanic.tex};
          \addplot[line width=1pt, Set1-C] table[x=x, y=y, col sep=comma]{data-c3900-data-simulation-plane_x1p54_u_tavgs.tex};

        \nextgroupplot[ymin=-0.4, ymax=1.45, xticklabels=\empty,yticklabels=\empty]
          
          \addplot[name path=lo3, draw=none] table[x=x, y expr=\thisrow{y}-\thisrow{std}, col sep=comma] {data-c3900-data-simulation-plane_x2p02_u_tavgs.tex};
          \addplot[name path=hi3, draw=none] table[x=x, y expr=\thisrow{y}+\thisrow{std}, col sep=comma] {data-c3900-data-simulation-plane_x2p02_u_tavgs.tex};
          \addplot[fill=Set1-C, fill opacity=0.3, draw=none] fill between[of=lo3 and hi3];
          \addplot[line width=0.9pt, Set1-A] table[x=x, y=y, col sep=comma]{data-c3900-data-reference-plane_x2p02-u-Dzanic.tex};
          \addplot[line width=1pt, Set1-C] table[x=x, y=y, col sep=comma]{data-c3900-data-simulation-plane_x2p02_u_tavgs.tex};
        
        \nextgroupplot[ymin=-0.45, ymax=0.45]
          \addplot[name path=lo4, draw=none] table[x=x, y expr=\thisrow{y}-\thisrow{std}, col sep=comma]{data-c3900-data-simulation-plane_x1p06_v_tavgs.tex};
          \addplot[name path=hi4, draw=none] table[x=x, y expr=\thisrow{y}+\thisrow{std}, col sep=comma]{data-c3900-data-simulation-plane_x1p06_v_tavgs.tex};
          \addplot[fill=Set1-C, fill opacity=0.3, draw=none] fill between[of=lo4 and hi4];
          \addplot[line width=0.9pt, Set1-A] table[x=x, y=y, col sep=comma]{data-c3900-data-reference-plane_x1p06-v-Dzanic.tex};
          \addplot[line width=1pt, Set1-C] table[x=x, y=y, col sep=comma]{data-c3900-data-simulation-plane_x1p06_v_tavgs.tex};

        \nextgroupplot[ymin=-0.45, ymax=0.45,yticklabels=\empty]
          \addplot[name path=lo5, draw=none] table[x=x, y expr=\thisrow{y}-\thisrow{std}, col sep=comma]{data-c3900-data-simulation-plane_x1p54_v_tavgs.tex};
          \addplot[name path=hi5, draw=none] table[x=x, y expr=\thisrow{y}+\thisrow{std}, col sep=comma]{data-c3900-data-simulation-plane_x1p54_v_tavgs.tex};
          \addplot[fill=Set1-C, fill opacity=0.3, draw=none] fill between[of=lo5 and hi5];
          \addplot[line width=0.9pt, Set1-A] table[x=x, y=y, col sep=comma]{data-c3900-data-reference-plane_x1p54-v-Dzanic.tex};
          \addplot[line width=1pt, Set1-C] table[x=x, y=y, col sep=comma]{data-c3900-data-simulation-plane_x1p54_v_tavgs.tex};

        \nextgroupplot[ymin=-0.45, ymax=0.45,yticklabels=\empty]
          \addplot[name path=lo6, draw=none] table[x=x, y expr=\thisrow{y}-\thisrow{std}, col sep=comma]{data-c3900-data-simulation-plane_x2p02_v_tavgs.tex};
          \addplot[name path=hi6, draw=none] table[x=x, y expr=\thisrow{y}+\thisrow{std}, col sep=comma]{data-c3900-data-simulation-plane_x2p02_v_tavgs.tex};
          \addplot[fill=Set1-C, fill opacity=0.3, draw=none] fill between[of=lo6 and hi6];
          \addplot[line width=0.9pt, Set1-A] table[x=x, y=y, col sep=comma]{data-c3900-data-reference-plane_x2p02-v-Dzanic.tex};
          \addplot[line width=1pt, Set1-C] table[x=x, y=y, col sep=comma]{data-c3900-data-simulation-plane_x2p02_v_tavgs.tex};
        
        \end{groupplot}
        
        \node[font=\footnotesize] at ($(group c1r2.south)+(0,-2.2em)$) {$x/D=1.06$};
        \node[font=\footnotesize] at ($(group c2r2.south)+(0,-2.2em)$) {$x/D=1.54$};
        \node[font=\footnotesize] at ($(group c3r2.south)+(0,-2.2em)$) {$x/D=2.02$};
        
        \node[font=\footnotesize, rotate=90] at ($(group c1r1.west)+(-2.6em,0)$) {$\langle U \rangle/U_{o}$};
        \node[font=\footnotesize, rotate=90] at ($(group c1r2.west)+(-2.6em,0)$) {$\langle V \rangle/U_{o}$};
        
    \end{tikzpicture}
    
    \caption{\label{fig:c3900-TS} First order time-averaged velocity profiles in the wake of cylinder with velocity averaged over $\sim$ \num{96} flow-passes.
             All profiles are within one standard deviation captured by \citet{Dzanic2022}.
             } 
    \end{figure}

A uniform inflow velocity $\boldsymbol{u} = (U_\infty, 0, 0)$ was set at inlet.
The cylinder surface was treated as a no-slip adiabatic wall, with the remaining boundaries set with a characteristic Riemann-invariant boundary condition. 
For validating the mesh and simulation setup, the \ac{rk45} time-stepper was used.
The flow was initialized with a run for ${\sim}24$ flow-passes over cylinder, following which first-order time-averaged turbulence statistics was captured in the wake of the cylinder for ${\sim}96$ flow-passes.
The simulation completed in ${\sim} 11\times 10^6$ time steps. 
A Q-criterion iso-contour plot is shown in \cref{fig:c3900-qc}.
The time-averaged turbulence statistics in the wake of the cylinder was validated with \citet{Dzanic2022}, and have been presented in \cref{fig:c3900-TS}.

This simulation setup is used as our test case for developing and demonstrating the load balancing strategy. 
Having validated the setup, we note that the statistics are accurate up to machine-precision across all tested cluster configurations; distribution of workload across allocated devices may perturb the solution across different configurations.

\section{Offline load balancing}
\label{sec:offline}

\subsection{Strategy}
\label{sec:offline-strategy}

We develop a diffusion-based repartitioning strategy that operates on a given partitioning $\pi$ towards a simulation run on $N_r$ ranks, with current element counts $\{n_i\}$ and target counts $\{n_i^{\star}\}$.
We construct a flow plan $\mathcal{M}$ for the element relocation across each interface $\Gamma^{ij}(\pi)$.

\subsubsection{Element flow planning}
\label{sec:flow-plan}

We construct a symmetric rank-interface matrix $F\in\mathbb{R}_{\ge 0}^{N_r\times N_r}$ whose entry $F_{ij}$ is the size of the inter-partition interface between ranks $i$ and $j$, as computed in Listing~\ref{Listing:flowmat}.
\begin{listing}[H]
\caption{Determining interface size per rank pair}
\label{Listing:flowmat}
\begin{MintedVerbatim}[commandchars=\\\{\}]
\PYG{k}{def}\PYG{+w}{ }\PYG{n+nf}{build\PYGZus{}F}\PYG{p}{(}\PYG{n}{comm}\PYG{p}{,} \PYG{n}{r\PYGZus{}i}\PYG{p}{,} \PYG{n}{con\PYGZus{}p}\PYG{p}{):}
    \PYG{n}{R} \PYG{o}{=} \PYG{n}{comm}\PYG{o}{.}\PYG{n}{size}
    \PYG{n}{adj\PYGZus{}mat} \PYG{o}{=} \PYG{n}{zeros}\PYG{p}{((}\PYG{n}{R}\PYG{p}{,} \PYG{n}{R}\PYG{p}{))}
    \PYG{k}{for} \PYG{n}{r\PYGZus{}j}\PYG{p}{,} \PYG{n}{c} \PYG{o+ow}{in} \PYG{n}{con\PYGZus{}p}\PYG{o}{.}\PYG{n}{items}\PYG{p}{():}
        \PYG{n}{adj\PYGZus{}mat}\PYG{p}{[}\PYG{n}{r\PYGZus{}i}\PYG{p}{,} \PYG{n}{r\PYGZus{}j}\PYG{p}{]} \PYG{o}{=} \PYG{n}{count}\PYG{p}{(}\PYG{n}{c}\PYG{p}{)}
    \PYG{k}{return} \PYG{n}{comm}\PYG{o}{.}\PYG{n}{allreduce}\PYG{p}{(}\PYG{n}{adj\PYGZus{}mat}\PYG{p}{,} \PYG{n}{op}\PYG{o}{=}\PYG{n}{SUM}\PYG{p}{)}
\end{MintedVerbatim}

\end{listing}
From $F$ we form the graph Laplacian $L=\mathrm{diag}(F\mathbf{1})-F$ and solve a reduced Laplacian system for a rank potential vector $\mathbf{p}$, with the right-hand side given by the current rank imbalance relative to the target element counts and one degree of freedom removed to account for the Laplacian nullspace \citep{Boillat1990}.
The resulting potential differences induce continuous edge flows from surplus ranks toward deficit ranks, weighted by the available interface sizes, and these flows are then converted into integer element-transfer counts for adjacent rank pairs. 
The plan is accumulated over passes until no rank has an excess or a deficit left to plan, or until a pass plans no element because the interface sizes $F_{ij}$ cap the remaining flow; a pass that plans nothing is a fixed point. Both conditions are exact, so no iteration count is chosen. The limit of four passes in Listing~\ref{Listing:flowplan} is only a guard: flow left unplanned when it binds is planned again by the next diffusion iteration, which recomputes the plan.
Listing~\ref{Listing:flowplan} implements this procedure, including the rescaling and rounding steps needed to ensure that the final transfer counts respect rank-local surplus and deficit constraints. 
\begin{listing}[H]
\caption{Determining element relocation counts per rank}
\label{Listing:flowplan}
\begin{MintedVerbatim}[commandchars=\\\{\}]
\PYG{k}{def}\PYG{+w}{ }\PYG{n+nf}{flow\PYGZus{}plan}\PYG{p}{(}\PYG{n}{comm}\PYG{p}{,} \PYG{n}{rank}\PYG{p}{,} \PYG{n}{facecnt}\PYG{p}{,} \PYG{n}{cur}\PYG{p}{,} \PYG{n}{tgt}\PYG{p}{,} \PYG{n}{max\PYGZus{}passes}\PYG{o}{=}\PYG{l+m+mi}{4}\PYG{p}{):}
    \PYG{n}{F} \PYG{o}{=} \PYG{n}{build\PYGZus{}F}\PYG{p}{(}\PYG{n}{comm}\PYG{p}{,} \PYG{n}{rank}\PYG{p}{,} \PYG{n}{facecnt}\PYG{p}{)}
    \PYG{n}{L} \PYG{o}{=} \PYG{n}{diag}\PYG{p}{(}\PYG{n}{F}\PYG{o}{.}\PYG{n}{sum}\PYG{p}{(}\PYG{l+m+mi}{1}\PYG{p}{))} \PYG{o}{\PYGZhy{}} \PYG{n}{F}          \PYG{c+c1}{\PYGZsh{} Laplacian of the rank graph}
    \PYG{n}{M} \PYG{o}{=} \PYG{n}{zeros\PYGZus{}like}\PYG{p}{(}\PYG{n}{F}\PYG{p}{,} \PYG{n}{dtype}\PYG{o}{=}\PYG{n}{int64}\PYG{p}{)}

    \PYG{k}{for} \PYG{n}{\PYGZus{}} \PYG{o+ow}{in} \PYG{n+nb}{range}\PYG{p}{(}\PYG{n}{max\PYGZus{}passes}\PYG{p}{):}     \PYG{c+c1}{\PYGZsh{} a guard: both breaks are exact}
        \PYG{n}{ex}\PYG{p}{,} \PYG{n}{df} \PYG{o}{=} \PYG{n}{maximum}\PYG{p}{(}\PYG{n}{cur} \PYG{o}{\PYGZhy{}} \PYG{n}{tgt}\PYG{p}{,} \PYG{l+m+mi}{0}\PYG{p}{),} \PYG{n}{maximum}\PYG{p}{(}\PYG{n}{tgt} \PYG{o}{\PYGZhy{}} \PYG{n}{cur}\PYG{p}{,} \PYG{l+m+mi}{0}\PYG{p}{)}
        \PYG{k}{if} \PYG{o+ow}{not} \PYG{n}{ex}\PYG{o}{.}\PYG{n}{any}\PYG{p}{()} \PYG{o+ow}{or} \PYG{o+ow}{not} \PYG{n}{df}\PYG{o}{.}\PYG{n}{any}\PYG{p}{():}
            \PYG{k}{break}

        \PYG{n}{p} \PYG{o}{=} \PYG{n}{zeros}\PYG{p}{(}\PYG{n+nb}{len}\PYG{p}{(}\PYG{n}{cur}\PYG{p}{))}         \PYG{c+c1}{\PYGZsh{} rank potential, rank 0 grounded}
        \PYG{n}{p}\PYG{p}{[}\PYG{l+m+mi}{1}\PYG{p}{:]} \PYG{o}{=} \PYG{n}{lstsq}\PYG{p}{(}\PYG{n}{L}\PYG{p}{[}\PYG{l+m+mi}{1}\PYG{p}{:,} \PYG{l+m+mi}{1}\PYG{p}{:],} \PYG{p}{(}\PYG{n}{ex} \PYG{o}{\PYGZhy{}} \PYG{n}{df}\PYG{p}{)[}\PYG{l+m+mi}{1}\PYG{p}{:])[}\PYG{l+m+mi}{0}\PYG{p}{]}

        \PYG{c+c1}{\PYGZsh{} Split each excess along the downhill interfaces, then cap the}
        \PYG{c+c1}{\PYGZsh{} inflow of each deficit rank at its deficit}
        \PYG{n}{T} \PYG{o}{=} \PYG{n}{F} \PYG{o}{*} \PYG{n}{maximum}\PYG{p}{(}\PYG{n}{p}\PYG{p}{[:,} \PYG{k+kc}{None}\PYG{p}{]} \PYG{o}{\PYGZhy{}} \PYG{n}{p}\PYG{p}{[}\PYG{k+kc}{None}\PYG{p}{,} \PYG{p}{:],} \PYG{l+m+mi}{0}\PYG{p}{)}
        \PYG{n}{P} \PYG{o}{=} \PYG{n}{nan\PYGZus{}to\PYGZus{}num}\PYG{p}{(}\PYG{n}{ex}\PYG{p}{[:,} \PYG{k+kc}{None}\PYG{p}{]} \PYG{o}{*} \PYG{n}{T} \PYG{o}{/} \PYG{n}{T}\PYG{o}{.}\PYG{n}{sum}\PYG{p}{(}\PYG{l+m+mi}{1}\PYG{p}{,} \PYG{n}{keepdims}\PYG{o}{=}\PYG{k+kc}{True}\PYG{p}{))}
        \PYG{n}{inflow} \PYG{o}{=} \PYG{n}{P}\PYG{o}{.}\PYG{n}{sum}\PYG{p}{(}\PYG{l+m+mi}{0}\PYG{p}{)}
        \PYG{n}{cap} \PYG{o}{=} \PYG{p}{(}\PYG{n}{df} \PYG{o}{\PYGZgt{}} \PYG{l+m+mi}{0}\PYG{p}{)} \PYG{o}{\PYGZam{}} \PYG{p}{(}\PYG{n}{inflow} \PYG{o}{\PYGZgt{}} \PYG{n}{df}\PYG{p}{)}
        \PYG{n}{P}\PYG{p}{[:,} \PYG{n}{cap}\PYG{p}{]} \PYG{o}{*=} \PYG{n}{df}\PYG{p}{[}\PYG{n}{cap}\PYG{p}{]} \PYG{o}{/} \PYG{n}{inflow}\PYG{p}{[}\PYG{n}{cap}\PYG{p}{]}

        \PYG{n}{S} \PYG{o}{=} \PYG{n}{round\PYGZus{}rows}\PYG{p}{(}\PYG{n}{P}\PYG{p}{,} \PYG{n}{ex}\PYG{p}{,} \PYG{n}{F}\PYG{p}{)}    \PYG{c+c1}{\PYGZsh{} largest remainder, ties to larger F}
        \PYG{k}{if} \PYG{o+ow}{not} \PYG{n}{S}\PYG{o}{.}\PYG{n}{any}\PYG{p}{():}             \PYG{c+c1}{\PYGZsh{} nothing planned: a fixed point}
            \PYG{k}{break}
        \PYG{n}{cur}\PYG{p}{,} \PYG{n}{M} \PYG{o}{=} \PYG{n}{cur} \PYG{o}{\PYGZhy{}} \PYG{n}{S}\PYG{o}{.}\PYG{n}{sum}\PYG{p}{(}\PYG{l+m+mi}{1}\PYG{p}{)} \PYG{o}{+} \PYG{n}{S}\PYG{o}{.}\PYG{n}{sum}\PYG{p}{(}\PYG{l+m+mi}{0}\PYG{p}{),} \PYG{n}{M} \PYG{o}{+} \PYG{n}{S}

    \PYG{k}{return} \PYG{n}{maximum}\PYG{p}{(}\PYG{n}{M} \PYG{o}{\PYGZhy{}} \PYG{n}{M}\PYG{o}{.}\PYG{n}{T}\PYG{p}{,} \PYG{l+m+mi}{0}\PYG{p}{)}
\end{MintedVerbatim}

\end{listing}

\subsubsection{Element diffusion metrics}
\label{sec:affinity}

With the flow matrix, we then identify elements most suitable to relocate from $r_i$ to $r_j$.
We define an affinity metric $a_i(e)$ that captures the extent to which element $e$ is connected with rank $r_i$ per a criterion $\Lambda$.
Two criteria are defined:
\begin{align}
  a^{F}_{i}(e) &= \#\{\text{faces of $e$ internal to } r_i\},    \label{eq:af-def}\\
  a^{V}_{i}(e) &= \#\{\text{vertices of $e$ internal to } r_i\}, \label{eq:av-def}
\end{align}
respectively.
For $e$ in $r_i$ on the interface with $r_j$, $a^{F}_{j}(e)$ counts the faces of $e$ shared with $r_j$, $a^{V}_{i}(e)$ counts the vertices of $e$ on no face shared with another rank, and $a^{V}_{j}(e)$ counts the vertices of $e$ on faces shared with $r_j$.
Since the effect of moving based on these criteria gives a 'diffusion' feel to it, we call relocation with $\Lambda=F$ as \ac{fdiff} and $\Lambda=V$ as \ac{vdiff}.

For each $e$ in $r_i$ interfacing with $r_j$, we build a per-element move-metric $\delta^{\Lambda}_{i\to j}(e)$ in the form
\begin{equation}
  \delta^{\Lambda}_{i\to j}(e) = a^{\Lambda}_{i}(e) - a^{\Lambda}_{j}(e), \qquad \Lambda\in\{F,V\},
  \label{eq:ab-def}
\end{equation}
where $a^{\Lambda}_{i}(e)$ is affinity of the element to $r_i$. 
The limits of $a^{F}_{i}(e)$ and $a^{V}_{i}(e)$ are determined by element types in the discretization.
By design, larger negative values indicate elements are more strongly tied to the $r_j$ than $r_i$, and are more suitable to move from $r_i$ to $r_j$.
Accordingly, for a given threshold $\tau$ we define the candidate set
\begin{equation}
  \mathcal{S}^{\Lambda}_{i\to j}(\tau) = \{\, e : \delta^{\Lambda}_{i\to j}(e) \le \tau \,\}.
  \label{eq:cand-set}
\end{equation}
Candidates are relocated in ascending $\delta^{\Lambda}_{i\to j}$, so the elements most tied to $r_j$ leave first. For $\Lambda=F$, moving $e$ alone cuts its $a^{F}_{i}$ faces and joins its $a^{F}_{j}$ faces, while faces shared with third ranks stay cut; $\delta^{F}_{i\to j}(e)$ is therefore exactly the change in face cut, and $\tau$ is the largest cut increase, in faces, admitted per relocated element.

\subsubsection{Diffusion iteration}

\begin{figure}[!ht]
  \centering
  \input{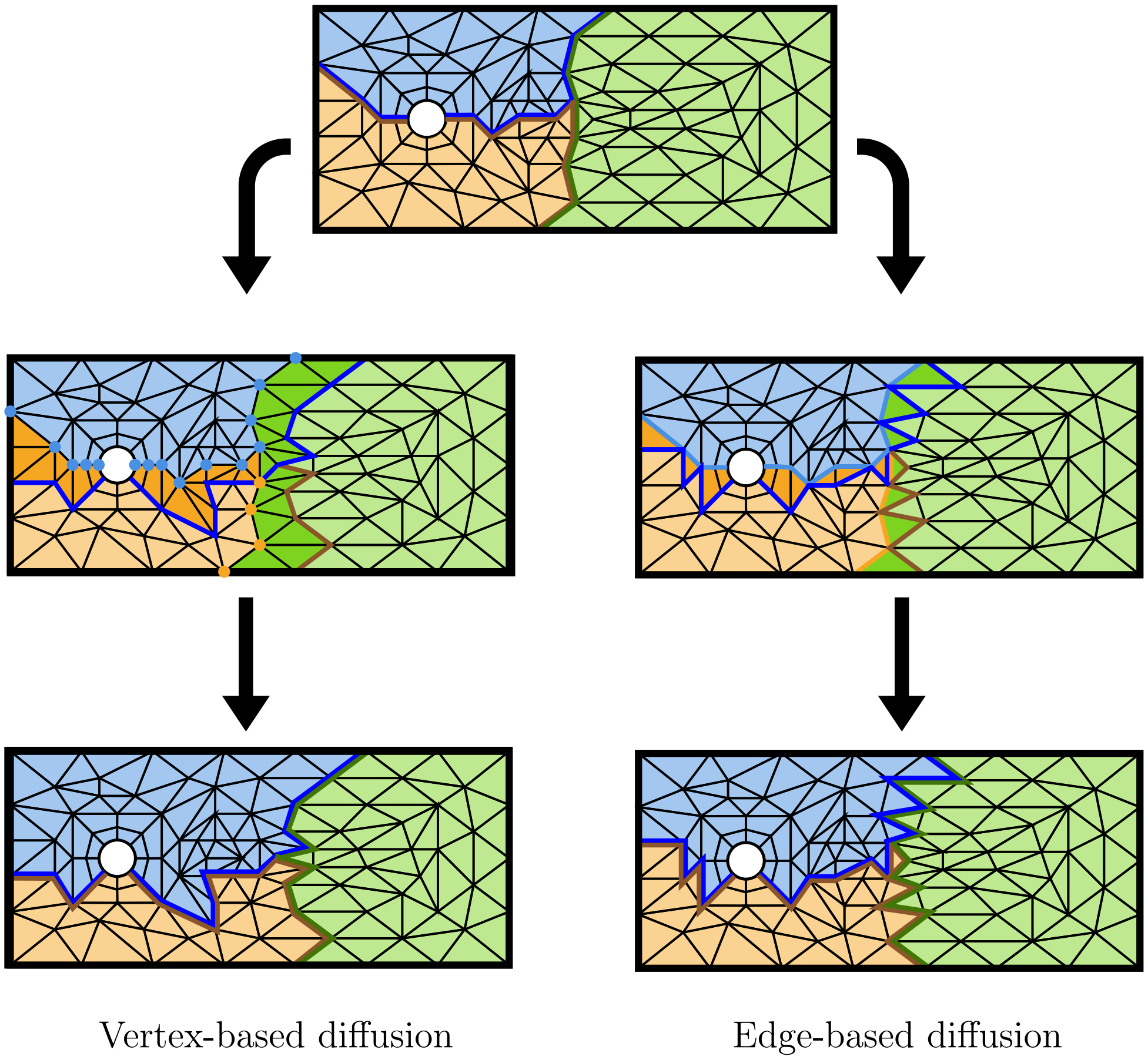}
  \caption{
  An illustrative diagram of element diffusion across an \ac{mpi} interface, where blue rank has the least cost and green rank has the highest cost, in accordance with \cref{fig:taskgraph-wait} illustration. 
  Here no threshold is applied ($\tau = \infty$).
  \label{fig:affinity}
  }
\end{figure}

The combination of flow matrix and per-element affinity metrics allow for a deterministic relocation of elements.
In practice, both \ac{fdiff} and \ac{vdiff} iterations excel in different phases of load balancing. 
\ac{vdiff} responds well towards relocating elements whilst maintaining a relatively low edge-cut with no threshold ($\tau = \infty$).
An interface element shares at least one face with $r_j$, so $\delta^{V}_{i\to j}(e) \le 0$ for every element type ($0$ for a hexahedron, $-2$ for a tetrahedron); any $\tau \ge 0$ therefore admits every interface element, and the ascending order of $\delta^{V}$ alone decides which elements leave first.
However, $\delta^{V}$ does not measure the change in face cut, which makes \ac{vdiff} poorly suited to fine-tuning load imbalances.
The converse is true for \ac{fdiff}, wherein $\tau = 0$ admits only moves that do not raise the face cut, which keeps the edge-cut low, whereas a large $\tau$ admits moves that raise it by up to $\tau$ faces each. 
The idea of vertex-based and face-based affinity is illustrated in \cref{fig:affinity}.

The use of a flow matrix enforces unidirectional element diffusion; this restricts the potential lowering of edge-cut possible with bidirectional element diffusion.
To explicitly aim towards lowering edge-cut without considering the target counts, we define a \ac{fsmooth} iteration which performs a face-based diffusion with $\tau=-1$ and without a flow matrix.
Since $\delta^{F}$ is the exact change in face cut, $\tau=-1$ admits only moves that, taken alone, lower the cut by at least one face, so \ac{fsmooth} is a greedy descent on the face cut that needs no further constant.
In practice, iteratively performing \ac{fsmooth} until no element moves after every single iteration of \ac{fdiff} or \ac{vdiff} resulted in superior partitioning.
Thus, the remainder of this paper shall refer to one diffusion iteration $\left[\Lambda, \tau \right]$ as a fixed sequence of computing the flow-matrix before the start of the diffusion, performing the \ac{vdiff} or \ac{fdiff} iteration, and finally performing \ac{fsmooth} until no element moves.
The moves of one \ac{fsmooth} pass are applied together, so two neighbouring elements can swap back and forth; the implementation therefore also stops when the moved count repeats, and limits \ac{fsmooth} to 20 passes as a guard. 

\subsubsection{Repartitioning step variations}
\label{sec:repartitioning-steps}
Each repartitioning step is defined as a repeated application of a sequence of diffusion iterations.
Where the number of applications is not fixed, the repetition stops once an application leaves the per-rank element counts unchanged; this fixed-point test needs no tolerance, and the implementation limits (10 applications in island removal, 100 when the start-up partitioning is made contiguous) are only guards.
With minor modifications to algorithm, a repartitioning step can also aim to add or remove partitions, or sculpt partitions that result in a high interface size.

\subsubsection{Enhancement: Partition addition/removal step}
\label{sec:parts-reconfiguration}

The number of partitions in the initial partitioning $N_c$ need not be the same as the target number of partitions $N_t$. 
If $N_c>N_t$, elements are diffused out of the partition via all the interfaces with vertex-based diffusion. 
If $N_c<N_t$, the new partition is initialized with one seed element at the inter-partition interface with the largest element count.
One seed element is the smallest possible start: the subsequent diffusion iterations grow the new partition to its target, so the seed fixes where the partition starts, not its size.
In both scenarios, $[V,\infty]$ is employed to diffuse elements into or out of the ranks.
Removal repeats the iteration, shipping the whole planned flow each time, until the partition is empty; the implementation limit of 100 iterations is only a guard. 

\subsubsection{Enhancement: Island removal step}
\label{sec:island-removal}

The volume of halo-exchange data is roughly proportional to the inter-partition interface size; partitionings with larger interfaces incur increased communication.
In the case of non-contiguous partitions --- where a partition has islands of elements with no common interface between these islands of elements --- we consider diffusing out all elements from the islands with lesser element counts.
Towards this, we perform $[V,\infty]$ targeting removing half the islands on each rank with each iteration until the partition becomes contiguous.
Each round removes $\lceil (n_{is}-1)/2 \rceil$ of the $n_{is}-1$ smaller islands of a rank, and at least one, so the fraction one half sets the number of rounds, about $\log_2 n_{is}$.
Rounds stop when every rank is contiguous or when a round leaves the per-rank counts unchanged; the implementation also ends after a round that started with at most two islands on every rank, since that round removes the remaining smaller island of each rank.
The island-removal step therefore involves checking and removing smaller islands in non-contiguous partitions.

\subsubsection{Enhancement: Outlier-removal and inlier-addition steps}
\label{sec:centroid}

Repartitioning may induce non-contiguous partitions when they are not favorably shaped, such as the case of ``tendrils'' or U-shaped partitions.
Thus, an island-removal step is immediately followed by outlier-removal and inlier-addition steps to shape the partitions favorably, to be as ``spherical'' as possible. 
This involves determining the mean of the centroid of each element in the partition and determining a per-element diffusion criterion purely from the distance between the element-centroid and per-rank partition centroids. 
In the outlier-removal step, \ac{fdiff} is applied to a fraction of elements geometrically far from the partition centroid into neighboring ranks, while in the inlier-addition step, \ac{vdiff} is applied to a fraction of elements geometrically close to the partition centroid from neighboring ranks.

\subsection{Offline implementation}
\label{sec:offline-implementation}

\begin{figure}[!htbp]
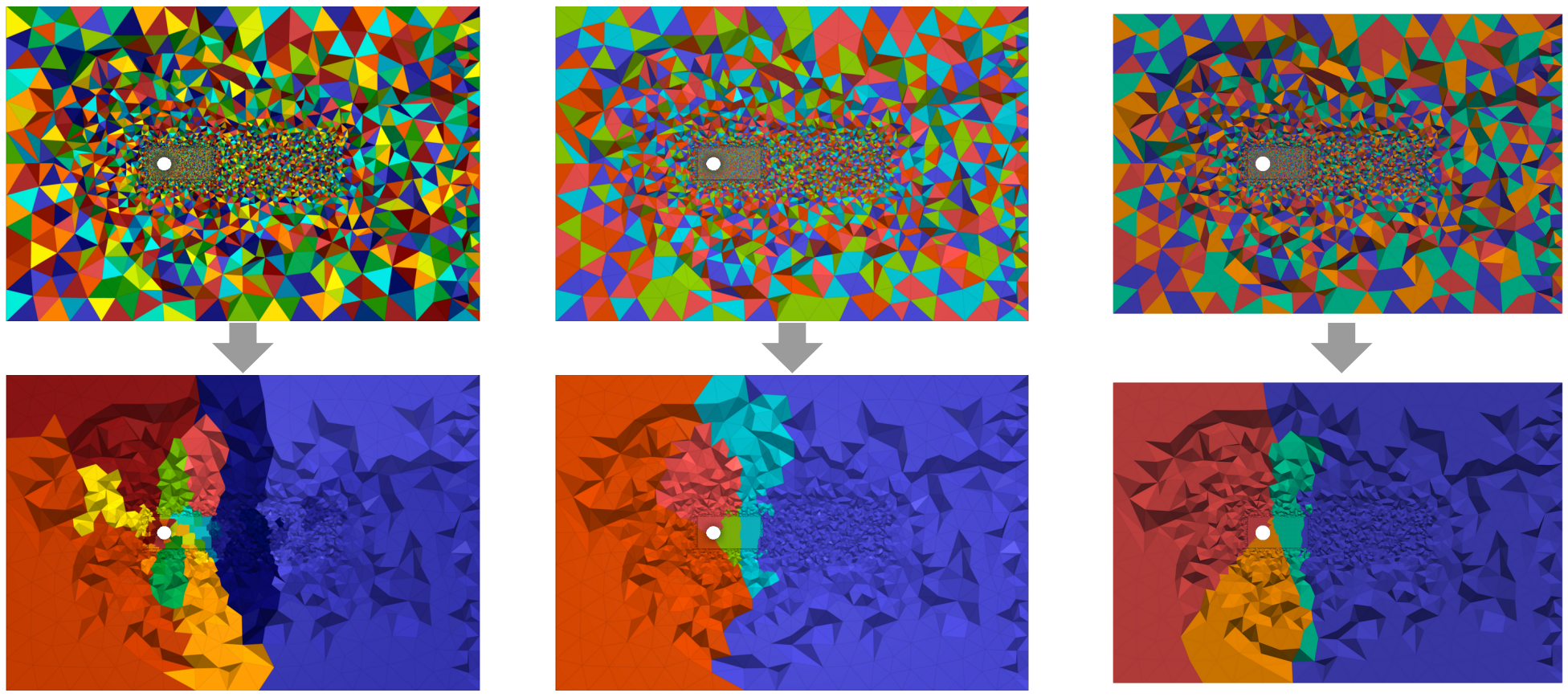

  \centering
  \subfloat[48 partitions \label{fig:gaR-remislands}]{\resizebox{0.33\linewidth}{!}{\input{screenshots-Launch-R-remislands}}}
  \subfloat[5 partitions \label{fig:gaM-remislands}]{\resizebox{0.33\linewidth}{!}{\input{screenshots-Grace-R-remislands}}}
  \subfloat[4 partitions \label{fig:gh200-remislands}]{\resizebox{0.33\linewidth}{!}{\input{screenshots-Vista-R-remislands}}}
  \caption{\label{fig:remislands} 
    One island-removal step performed for repartitioning $\pi^R \longrightarrow \pi^C$. The partitioning at each iteration is depicted with a crinkle cut of the three-dimensional mesh perpendicular to cylinder axis at $(0,0,1)$. A rainbow-desaturated color code was adopted to denote elements in each partition in Paraview.
  }
\end{figure}

To demonstrate repartitioning with enhancements, we consider a random assignment of elements to each rank as our partitioning $\pi^R$ , over the C3900 case mesh.
Towards this, partitioning with $N = 48$, $N = 5$ and $N = 4$ were considered, matching the number of devices in each of the three setups of \cref{tab:cluster-setups}.
One island-removal step was performed on them to create a contiguous partition $\pi^C$.
A crinkle-clip view of the initial and final partitioning over the offline partitioning is shown in \cref{fig:remislands}.

\section{Online load balancing}
\label{sec:online}

\subsection{Strategy}
\label{sec:online-strategy}

Our proposed online load balancing strategy has three stages.
First, we convert the observed per-rank costs into a set of target element counts.
Next, we construct an integer flow plan matrix $\mathbf{M}\in\mathbb{Z}_{\ge 0}^{\mathcal{R}\times \mathcal{R}}$ specifying the number of elements to be relocated between adjacent ranks.
Finally, we actualise this flow plan by selecting and relocating interface-adjacent elements using an affinity-driven diffusion procedure designed to keep the edge cut low.

\subsubsection{Rank-wise timing data}
\label{sec:timing-data}

We instrument one \ac{rhs} evaluation and, on each rank $r_i$, record its wall-time duration $t^{all}_i$ together with time spent blocked at \ac{mpi} request-completion barriers. 
To analyze the kernels resulting in the wait time accumulated in the request-completion barriers, we separate rank-local progress from time-blocking waiting progress of remote ranks $r_j$ and attribute delays due to communication to directed rank pairs $(i,j)$, as shown in Listing~\ref{code:sendrecv}.
\begin{listing}[!tb]
\caption{Registering each persistent request with its direction and peer rank}
\label{code:sendrecv}
\begin{MintedVerbatim}[commandchars=\\\{\}]
\PYG{k}{class}\PYG{+w}{ }\PYG{n+nc}{XchgMatrix}\PYG{p}{:}
    \PYG{k}{def}\PYG{+w}{ }\PYG{n+nf+fm}{\PYGZus{}\PYGZus{}init\PYGZus{}\PYGZus{}}\PYG{p}{(}\PYG{n+nb+bp}{self}\PYG{p}{,} \PYG{n}{comm}\PYG{p}{,} \PYG{n}{buf}\PYG{p}{,} \PYG{n}{req\PYGZus{}info}\PYG{p}{):}
        \PYG{n+nb+bp}{self}\PYG{o}{.}\PYG{n}{comm} \PYG{o}{=} \PYG{n}{comm}
        \PYG{n+nb+bp}{self}\PYG{o}{.}\PYG{n}{buf} \PYG{o}{=} \PYG{n}{buf}
        \PYG{n+nb+bp}{self}\PYG{o}{.}\PYG{n}{req\PYGZus{}info} \PYG{o}{=} \PYG{n}{req\PYGZus{}info}

    \PYG{k}{def}\PYG{+w}{ }\PYG{n+nf}{recvreq}\PYG{p}{(}\PYG{n+nb+bp}{self}\PYG{p}{,} \PYG{n}{peer}\PYG{p}{,} \PYG{n}{tag}\PYG{p}{):}
        \PYG{n}{r} \PYG{o}{=} \PYG{n+nb+bp}{self}\PYG{o}{.}\PYG{n}{comm}\PYG{o}{.}\PYG{n}{Recv\PYGZus{}init}\PYG{p}{(}\PYG{n+nb+bp}{self}\PYG{o}{.}\PYG{n}{buf}\PYG{p}{,} \PYG{n}{peer}\PYG{p}{,} \PYG{n}{tag}\PYG{p}{)}
        \PYG{n+nb+bp}{self}\PYG{o}{.}\PYG{n}{req\PYGZus{}info}\PYG{p}{[}\PYG{n+nb}{id}\PYG{p}{(}\PYG{n}{r}\PYG{p}{)]} \PYG{o}{=} \PYG{p}{(}\PYG{l+s+s2}{\PYGZdq{}recv\PYGZdq{}}\PYG{p}{,} \PYG{n}{peer}\PYG{p}{)}
        \PYG{k}{return} \PYG{n}{r}

    \PYG{k}{def}\PYG{+w}{ }\PYG{n+nf}{sendreq}\PYG{p}{(}\PYG{n+nb+bp}{self}\PYG{p}{,} \PYG{n}{peer}\PYG{p}{,} \PYG{n}{tag}\PYG{p}{):}
        \PYG{n}{r} \PYG{o}{=} \PYG{n+nb+bp}{self}\PYG{o}{.}\PYG{n}{comm}\PYG{o}{.}\PYG{n}{Send\PYGZus{}init}\PYG{p}{(}\PYG{n+nb+bp}{self}\PYG{o}{.}\PYG{n}{buf}\PYG{p}{,} \PYG{n}{peer}\PYG{p}{,} \PYG{n}{tag}\PYG{p}{)}
        \PYG{n+nb+bp}{self}\PYG{o}{.}\PYG{n}{req\PYGZus{}info}\PYG{p}{[}\PYG{n+nb}{id}\PYG{p}{(}\PYG{n}{r}\PYG{p}{)]} \PYG{o}{=} \PYG{p}{(}\PYG{l+s+s2}{\PYGZdq{}send\PYGZdq{}}\PYG{p}{,} \PYG{n}{peer}\PYG{p}{)}
        \PYG{k}{return} \PYG{n}{r}
\end{MintedVerbatim}

\end{listing}
Let $R$ denote the number of \ac{mpi} ranks, indexed by $i,j\in\{0,\dots,R-1\}$.
During each observed \ac{rhs} evaluation on $\mathcal{R}$ MPI ranks, we record, on every $r_i\in \mathcal{R}$, the total graph duration $ t^{all}_i$.
This is given in Listing \ref{code:waitsome}.
\begin{listing}[!tb]
\caption{Attributing time blocked in \texttt{Waitsome} to the peers of the completed requests}
\label{code:waitsome}
\begin{MintedVerbatim}[commandchars=\\\{\}]
\PYG{k}{class}\PYG{+w}{ }\PYG{n+nc}{WaitsomeCapture}\PYG{p}{:}
    \PYG{k}{def}\PYG{+w}{ }\PYG{n+nf+fm}{\PYGZus{}\PYGZus{}init\PYGZus{}\PYGZus{}}\PYG{p}{(}\PYG{n+nb+bp}{self}\PYG{p}{,} \PYG{n}{comm}\PYG{p}{,} \PYG{n}{req\PYGZus{}info}\PYG{p}{,} \PYG{n}{n}\PYG{p}{):}
        \PYG{n+nb+bp}{self}\PYG{o}{.}\PYG{n}{all\PYGZus{}times} \PYG{o}{=} \PYG{n}{deque}\PYG{p}{(}\PYG{n}{maxlen}\PYG{o}{=}\PYG{n}{n}\PYG{p}{)}
        \PYG{n+nb+bp}{self}\PYG{o}{.}\PYG{n}{send\PYGZus{}waits} \PYG{o}{=} \PYG{p}{[}\PYG{n}{deque}\PYG{p}{(}\PYG{n}{maxlen}\PYG{o}{=}\PYG{n}{n}\PYG{p}{)} \PYG{k}{for} \PYG{n}{\PYGZus{}} \PYG{o+ow}{in} \PYG{n+nb}{range}\PYG{p}{(}\PYG{n}{comm}\PYG{o}{.}\PYG{n}{size}\PYG{p}{)]}
        \PYG{n+nb+bp}{self}\PYG{o}{.}\PYG{n}{recv\PYGZus{}waits} \PYG{o}{=} \PYG{p}{[}\PYG{n}{deque}\PYG{p}{(}\PYG{n}{maxlen}\PYG{o}{=}\PYG{n}{n}\PYG{p}{)} \PYG{k}{for} \PYG{n}{\PYGZus{}} \PYG{o+ow}{in} \PYG{n+nb}{range}\PYG{p}{(}\PYG{n}{comm}\PYG{o}{.}\PYG{n}{size}\PYG{p}{)]}
        \PYG{n+nb+bp}{self}\PYG{o}{.}\PYG{n}{req\PYGZus{}info} \PYG{o}{=} \PYG{n}{req\PYGZus{}info}

    \PYG{k}{def}\PYG{+w}{ }\PYG{n+nf}{waitall}\PYG{p}{(}\PYG{n+nb+bp}{self}\PYG{p}{,} \PYG{n}{reqs}\PYG{p}{):}
        \PYG{n}{lreqs} \PYG{o}{=} \PYG{n+nb}{list}\PYG{p}{(}\PYG{n}{reqs}\PYG{p}{)}
        \PYG{n}{t0} \PYG{o}{=} \PYG{n}{perf\PYGZus{}counter}\PYG{p}{()}

        \PYG{k}{while} \PYG{k+kc}{True}\PYG{p}{:}
            \PYG{n}{a} \PYG{o}{=} \PYG{n}{perf\PYGZus{}counter}\PYG{p}{()}
            \PYG{n}{idxs} \PYG{o}{=} \PYG{n}{Prequest}\PYG{o}{.}\PYG{n}{Waitsome}\PYG{p}{(}\PYG{n}{lreqs}\PYG{p}{)}
            \PYG{n}{b} \PYG{o}{=} \PYG{n}{perf\PYGZus{}counter}\PYG{p}{()}
            \PYG{k}{if} \PYG{n}{idxs} \PYG{o+ow}{is} \PYG{k+kc}{None}\PYG{p}{:}
                \PYG{k}{break}

            \PYG{n}{share} \PYG{o}{=} \PYG{p}{(}\PYG{n}{b} \PYG{o}{\PYGZhy{}} \PYG{n}{a}\PYG{p}{)} \PYG{o}{/} \PYG{p}{(}\PYG{n+nb}{len}\PYG{p}{(}\PYG{n}{idxs}\PYG{p}{)} \PYG{o+ow}{or} \PYG{l+m+mi}{1}\PYG{p}{)}
            \PYG{k}{for} \PYG{n}{k} \PYG{o+ow}{in} \PYG{n}{idxs}\PYG{p}{:}
                \PYG{n}{kind}\PYG{p}{,} \PYG{n}{peer} \PYG{o}{=} \PYG{n+nb+bp}{self}\PYG{o}{.}\PYG{n}{req\PYGZus{}info}\PYG{p}{[}\PYG{n+nb}{id}\PYG{p}{(}\PYG{n}{lreqs}\PYG{p}{[}\PYG{n}{k}\PYG{p}{])]}
                \PYG{k}{if} \PYG{n}{kind} \PYG{o}{==} \PYG{l+s+s2}{\PYGZdq{}send\PYGZdq{}}\PYG{p}{:}
                    \PYG{n+nb+bp}{self}\PYG{o}{.}\PYG{n}{send\PYGZus{}waits}\PYG{p}{[}\PYG{n}{peer}\PYG{p}{]}\PYG{o}{.}\PYG{n}{append}\PYG{p}{(}\PYG{n}{share}\PYG{p}{)}
                \PYG{k}{else}\PYG{p}{:}
                    \PYG{n+nb+bp}{self}\PYG{o}{.}\PYG{n}{recv\PYGZus{}waits}\PYG{p}{[}\PYG{n}{peer}\PYG{p}{]}\PYG{o}{.}\PYG{n}{append}\PYG{p}{(}\PYG{n}{share}\PYG{p}{)}
                \PYG{n}{lreqs}\PYG{p}{[}\PYG{n}{k}\PYG{p}{]} \PYG{o}{=} \PYG{n}{MPI}\PYG{o}{.}\PYG{n}{REQUEST\PYGZus{}NULL}

        \PYG{n+nb+bp}{self}\PYG{o}{.}\PYG{n}{all\PYGZus{}times}\PYG{o}{.}\PYG{n}{append}\PYG{p}{(}\PYG{n}{perf\PYGZus{}counter}\PYG{p}{()} \PYG{o}{\PYGZhy{}} \PYG{n}{t0}\PYG{p}{)}
\end{MintedVerbatim}

\end{listing}
We then decompose the time spent inside MPI completion calls into two directed $\mathcal{R}\times \mathcal{R}$ matrices, $t^{\mathrm{send}}_{i,j}$ and $t^{\mathrm{recv}}_{i,j}$, with $i,j \in \{0,\dots,R-1\}$.
Here, $t^{\mathrm{send}}_{i,j}$ is time on $r_i$ spent blocked in completion calls in which one or more \emph{outgoing} requests from $r_i$ to $r_j$ complete, and $t^{\mathrm{recv}}_{i,j}$ is defined analogously for \emph{incoming} requests from $r_j$ to $r_i$.
When multiple requests complete in one completion call we split the blocked interval equally across those requests.
\texttt{MPI\_Waitsome} reports which requests completed in a call but not when each one did, so the blocked interval cannot be attributed more finely; the equal split treats the completed requests symmetrically and conserves the blocked interval.

We collect these quantities over a window $\mathcal{W}$ of \ac{rhs} evaluations and consider median data to ignore effects of outliers:
\begin{gather}
t^{\mathrm{all}}_i = \mathrm{median}_{n\in\mathcal{W}}\, t^{\mathrm{all}}_i(n), \\
t^{\mathrm{send}}_{i,j} = \mathrm{median}_{n\in\mathcal{W}}\, t^{\mathrm{send}}_{i,j}(n), \qquad
t^{\mathrm{recv}}_{i,j} = \mathrm{median}_{n\in\mathcal{W}}\, t^{\mathrm{recv}}_{i,j}(n).
\end{gather}
The median has no parameter and a breakdown point of 50\%, so slow evaluations affecting fewer than half of $\mathcal{W}$ cannot move it outside the range of the remaining samples.

For each rank $i$ we compress the pairwise matrices into three scalar summaries:
\begin{align}
  s^{out}_i &= \sum_{j} t^{\mathrm{send}}_{i,j},
  && \text{completion-blocked time on $r_i$ for outgoing requests}, \label{eq:sout}\\
  r^{in}_i\ &= \sum_{j} t^{\mathrm{recv}}_{i,j},
  && \text{completion-blocked time on $r_i$ for incoming requests}, \label{eq:rin}\\
  r^{out}_i &= \sum_{j} t^{\mathrm{recv}}_{j,i},
  && \text{incoming-wait time on $r_j$ towards requests from $r_i$}. \label{eq:rout}
\end{align}
To elaborate, $r^{in}_i$ measures how strongly $r_i$ is delayed by its neighbors through missing interface data.
Conversely, $r^{out}_i$ measures how strongly $r_i$ delays its neighbors, in the specific sense that those neighbors spend time blocked in receive-completion calls while waiting for data originating from $r_i$.

\subsubsection{A cost model for diffusion-based redistribution}
\label{sec:cost-model}

Considering a high computation-communication overlap by design of task-graphs run across multiple ranks, we attempt to capture the time taken by each rank towards purely performing computations as compute time: 
\begin{equation}
t^{c}_i \equiv t^{all}_i - \bigl(r^{in}_i + s^{out}_i\bigr),
\end{equation}
as the portion of the measured interval not spent blocked inside \ac{mpi} completion routines.
The quantity $t^{\mathrm{c}}_i$ aggregates all non-MPI work that elapses within the timed interval; this excludes postprocessing time performed outside of the execution of the task graphs (e.g. solution writing, NaN-check reductions, etc.).

However, local waiting alone is insufficient: a rank may wait little yet induce substantial waiting on its neighbors.
We therefore define the per-rank cost
\begin{equation}
  C_i = t^{c}_i + r^{out}_i.
  \label{eq:cost-def}
\end{equation}
which penalizes both slow rank-local progress and neighbor delay induced by late outgoing dependencies. 

\begin{figure}[!htbp]
  \resizebox{0.95\linewidth}{!}{\tikzset {_pjcydyaxr/.code = {\pgfsetadditionalshadetransform{ \pgftransformshift{\pgfpoint{0 bp } { 0 bp }  }  \pgftransformrotate{-90 }  \pgftransformscale{2 }  }}}
\pgfdeclarehorizontalshading{_oq0pz9iqu}{150bp}{rgb(0bp)=(0.82,0.01,0.11);
rgb(37.5bp)=(0.82,0.01,0.11);
rgb(40.044642857142854bp)=(0.49,0.83,0.13);
rgb(62.5bp)=(0.49,0.83,0.13);
rgb(100bp)=(0.49,0.83,0.13)}
\tikzset{_p7ke1ysnr/.code = {\pgfsetadditionalshadetransform{\pgftransformshift{\pgfpoint{0 bp } { 0 bp }  }  \pgftransformrotate{-90 }  \pgftransformscale{2 } }}}
\pgfdeclarehorizontalshading{_d4wkii10n} {150bp} {color(0bp)=(transparent!50);
color(37.5bp)=(transparent!50);
color(40.044642857142854bp)=(transparent!70);
color(62.5bp)=(transparent!50);
color(100bp)=(transparent!50) } 
\pgfdeclarefading{_vh7agwv78}{\tikz \fill[shading=_d4wkii10n,_p7ke1ysnr] (0,0) rectangle (50bp,50bp); }

\tikzset {_3r29d49rs/.code = {\pgfsetadditionalshadetransform{ \pgftransformshift{\pgfpoint{0 bp } { 0 bp }  }  \pgftransformrotate{-90 }  \pgftransformscale{2 }  }}}
\pgfdeclarehorizontalshading{_gvo6jzv9d}{150bp}{rgb(0bp)=(0.82,0.01,0.11);
rgb(37.5bp)=(0.82,0.01,0.11);
rgb(40.044642857142854bp)=(0.96,0.65,0.14);
rgb(62.5bp)=(0.96,0.65,0.14);
rgb(100bp)=(0.96,0.65,0.14)}
\tikzset{_2tcg8wg7q/.code = {\pgfsetadditionalshadetransform{\pgftransformshift{\pgfpoint{0 bp } { 0 bp }  }  \pgftransformrotate{-90 }  \pgftransformscale{2 } }}}
\pgfdeclarehorizontalshading{_277egn23a} {150bp} {color(0bp)=(transparent!50);
color(37.5bp)=(transparent!50);
color(40.044642857142854bp)=(transparent!70);
color(62.5bp)=(transparent!50);
color(100bp)=(transparent!50) } 
\pgfdeclarefading{_kmwmpffsp}{\tikz \fill[shading=_277egn23a,_2tcg8wg7q] (0,0) rectangle (50bp,50bp); }

\tikzset {_ugposdjb5/.code = {\pgfsetadditionalshadetransform{ \pgftransformshift{\pgfpoint{0 bp } { 0 bp }  }  \pgftransformrotate{-90 }  \pgftransformscale{2 }  }}}
\pgfdeclarehorizontalshading{_4hn3ycus6}{150bp}{rgb(0bp)=(0.82,0.01,0.11);
rgb(37.5bp)=(0.82,0.01,0.11);
rgb(40.044642857142854bp)=(0.29,0.56,0.89);
rgb(62.5bp)=(0.29,0.56,0.89);
rgb(100bp)=(0.29,0.56,0.89)}
\tikzset{_q36z5tizs/.code = {\pgfsetadditionalshadetransform{\pgftransformshift{\pgfpoint{0 bp } { 0 bp }  }  \pgftransformrotate{-90 }  \pgftransformscale{2 } }}}
\pgfdeclarehorizontalshading{_w5cqd4ohz} {150bp} {color(0bp)=(transparent!50);
color(37.5bp)=(transparent!50);
color(40.044642857142854bp)=(transparent!70);
color(62.5bp)=(transparent!50);
color(100bp)=(transparent!50) } 
\pgfdeclarefading{_t36k4yp5u}{\tikz \fill[shading=_w5cqd4ohz,_q36z5tizs] (0,0) rectangle (50bp,50bp); } 
\tikzset{every picture/.style={line width=0.75pt}} %

\begin{tikzpicture}[x=0.75pt,y=0.75pt,yscale=-1,xscale=1]

\draw  [draw opacity=0][fill={rgb, 255:red, 208; green, 2; blue, 27 }  ,fill opacity=0.3 ] (610,20) -- (630,20) -- (630,35.31) -- (610,35.31) -- cycle ;
\draw  [draw opacity=0][fill={rgb, 255:red, 208; green, 2; blue, 27 }  ,fill opacity=0.3 ] (590,20) -- (610,20) -- (610,42.95) -- (590,42.95) -- cycle ;
\draw  [draw opacity=0][fill={rgb, 255:red, 208; green, 2; blue, 27 }  ,fill opacity=0.3 ] (630,20) -- (650,20) -- (650,26.2) -- (630,26.2) -- cycle ;
\path  [shading=_oq0pz9iqu,_pjcydyaxr,path fading= _vh7agwv78 ,fading transform={xshift=2}] (140,20) -- (160,20) -- (160,140) -- (140,140) -- cycle ; %
 \draw   (140,20) -- (160,20) -- (160,140) -- (140,140) -- cycle ; %

\draw  [draw opacity=0] (200,60) -- (259.97,60) -- (259.97,119.97) -- (200,119.97) -- cycle ; \draw   (219.99,60) -- (219.99,119.97)(239.98,60) -- (239.98,119.97) ; \draw   (200,79.99) -- (259.97,79.99)(200,99.98) -- (259.97,99.98) ; \draw   (200,60) -- (259.97,60) -- (259.97,119.97) -- (200,119.97) -- cycle ;
\draw  [draw opacity=0] (329.99,60) -- (389.96,60) -- (389.96,119.97) -- (329.99,119.97) -- cycle ; \draw   (349.98,60) -- (349.98,119.97)(369.97,60) -- (369.97,119.97) ; \draw   (329.99,79.99) -- (389.96,79.99)(329.99,99.98) -- (389.96,99.98) ; \draw   (329.99,60) -- (389.96,60) -- (389.96,119.97) -- (329.99,119.97) -- cycle ;
\draw  [fill={rgb, 255:red, 0; green, 0; blue, 0 }  ,fill opacity=1 ] (200,60) -- (220,60) -- (220,80) -- (200,80) -- cycle ;
\draw  [fill={rgb, 255:red, 0; green, 0; blue, 0 }  ,fill opacity=1 ] (220,80) -- (240,80) -- (240,100) -- (220,100) -- cycle ;
\draw  [fill={rgb, 255:red, 0; green, 0; blue, 0 }  ,fill opacity=1 ] (240,100) -- (260,100) -- (260,120) -- (240,120) -- cycle ;
\draw  [fill={rgb, 255:red, 0; green, 0; blue, 0 }  ,fill opacity=1 ] (329.99,60) -- (349.99,60) -- (349.99,80) -- (329.99,80) -- cycle ;
\draw  [fill={rgb, 255:red, 0; green, 0; blue, 0 }  ,fill opacity=1 ] (349.99,80) -- (369.99,80) -- (369.99,100) -- (349.99,100) -- cycle ;
\draw  [fill={rgb, 255:red, 0; green, 0; blue, 0 }  ,fill opacity=1 ] (369.99,100) -- (389.99,100) -- (389.99,120) -- (369.99,120) -- cycle ;
\draw  [fill={rgb, 255:red, 208; green, 2; blue, 27 }  ,fill opacity=1 ] (200,80) -- (220,80) -- (220,100) -- (200,100) -- cycle ;
\draw  [fill={rgb, 255:red, 208; green, 2; blue, 27 }  ,fill opacity=0.69 ] (240,80) -- (260,80) -- (260,100) -- (240,100) -- cycle ;
\draw  [fill={rgb, 255:red, 208; green, 2; blue, 27 }  ,fill opacity=0.49 ] (349.99,60) -- (369.99,60) -- (369.99,80) -- (349.99,80) -- cycle ;
\draw  [fill={rgb, 255:red, 208; green, 2; blue, 27 }  ,fill opacity=1 ] (349.99,100) -- (369.99,100) -- (369.99,120) -- (349.99,120) -- cycle ;
\draw  [fill={rgb, 255:red, 208; green, 2; blue, 27 }  ,fill opacity=0.69 ] (240,60) -- (260,60) -- (260,80) -- (240,80) -- cycle ;
\draw  [fill={rgb, 255:red, 208; green, 2; blue, 27 }  ,fill opacity=0.49 ] (329.99,100) -- (349.99,100) -- (349.99,120) -- (329.99,120) -- cycle ;
\draw  [draw opacity=0] (519.99,120) -- (460.02,120) -- (460.02,60.03) -- (519.99,60.03) -- cycle ; \draw   (500,120) -- (500,60.03)(480.01,120) -- (480.01,60.03) ; \draw   (519.99,100.01) -- (460.02,100.01)(519.99,80.02) -- (460.02,80.02) ; \draw   (519.99,120) -- (460.02,120) -- (460.02,60.03) -- (519.99,60.03) -- cycle ;
\draw  [fill={rgb, 255:red, 0; green, 0; blue, 0 }  ,fill opacity=1 ] (519.99,120) -- (499.99,120) -- (499.99,100) -- (519.99,100) -- cycle ;
\draw  [fill={rgb, 255:red, 0; green, 0; blue, 0 }  ,fill opacity=1 ] (499.99,100) -- (479.99,100) -- (479.99,80) -- (499.99,80) -- cycle ;
\draw  [fill={rgb, 255:red, 0; green, 0; blue, 0 }  ,fill opacity=1 ] (479.99,80) -- (459.99,80) -- (459.99,60) -- (479.99,60) -- cycle ;
\draw  [fill={rgb, 255:red, 144; green, 19; blue, 254 }  ,fill opacity=0.5 ] (479.99,100) -- (459.99,100) -- (459.99,80) -- (479.99,80) -- cycle ;
\draw  [fill={rgb, 255:red, 144; green, 19; blue, 254 }  ,fill opacity=1 ] (520,100.01) -- (500,100.01) -- (500,80.01) -- (520,80.01) -- cycle ;
\draw  [fill={rgb, 255:red, 144; green, 19; blue, 254 }  ,fill opacity=0.5 ] (519.99,80) -- (499.99,80) -- (499.99,60) -- (519.99,60) -- cycle ;
\draw  [draw opacity=0][fill={rgb, 255:red, 74; green, 144; blue, 226 }  ,fill opacity=0.5 ] (590,50) -- (610,50) -- (610,140) -- (590,140) -- cycle ;
\draw  [draw opacity=0][fill={rgb, 255:red, 126; green, 211; blue, 33 }  ,fill opacity=0.5 ] (630,40) -- (650,40) -- (650,140) -- (630,140) -- cycle ;
\draw  [draw opacity=0][fill={rgb, 255:red, 245; green, 166; blue, 35 }  ,fill opacity=0.5 ] (610,35.31) -- (630,35.31) -- (630,140) -- (610,140) -- cycle ;
\path  [shading=_gvo6jzv9d,_3r29d49rs,path fading= _kmwmpffsp ,fading transform={xshift=2}] (120,20) -- (140,20) -- (140,140) -- (120,140) -- cycle ; %
 \draw   (120,20) -- (140,20) -- (140,140) -- (120,140) -- cycle ; %

\path  [shading=_4hn3ycus6,_ugposdjb5,path fading= _t36k4yp5u ,fading transform={xshift=2}] (100,20) -- (120,20) -- (120,140) -- (100,140) -- cycle ; %
 \draw   (100,20) -- (120,20) -- (120,140) -- (100,140) -- cycle ; %

\draw  [draw opacity=0][fill={rgb, 255:red, 0; green, 0; blue, 0 }  ,fill opacity=1 ] (438.91,83.91) -- (442.09,83.91) -- (442.09,89.81) -- (448,89.81) -- (448,93) -- (442.09,93) -- (442.09,98.91) -- (438.91,98.91) -- (438.91,93) -- (433,93) -- (433,89.81) -- (438.91,89.81) -- cycle ;
\draw  [line width=1.5]  (171,90.91) -- (186,90.91) -- (186,91.91) -- (171,91.91) -- cycle ;
\draw   (563,88) -- (578,88) -- (578,89) -- (563,89) -- cycle ;
\draw   (563,94) -- (578,94) -- (578,95) -- (563,95) -- cycle ;
\draw  [draw opacity=0][fill={rgb, 255:red, 144; green, 19; blue, 254 }  ,fill opacity=0.5 ] (630,26.2) -- (650,26.2) -- (650,40) -- (630,40) -- cycle ;
\draw  [draw opacity=0][fill={rgb, 255:red, 144; green, 19; blue, 254 }  ,fill opacity=0.5 ] (590,43) -- (610,43) -- (610,50) -- (590,50) -- cycle ;
\draw   (590,42.95) -- (610,42.95) -- (610,140) -- (590,140) -- cycle ;
\draw   (630,26.2) -- (650,26.2) -- (650,140) -- (630,140) -- cycle ;
\draw   (610,35.31) -- (630,35.31) -- (630,140) -- (610,140) -- cycle ;
\draw  [line width=1.5]  (303,90.91) -- (318,90.91) -- (318,91.91) -- (303,91.91) -- cycle ;

\draw (122.25,145.15) node [anchor=north west][inner sep=0.75pt]  [font=\small]  {$t_{i}^{all}$};
\draw (228.25,143.31) node [anchor=north west][inner sep=0.75pt]  [font=\small]  {$s_{i}^{out}$};
\draw (360.25,143.81) node [anchor=north west][inner sep=0.75pt]  [font=\small]  {$r_{i}^{in}$};
\draw (488.25,143.31) node [anchor=north west][inner sep=0.75pt]  [font=\small]  {$r_{i}^{out}$};
\draw (612.25,143.81) node [anchor=north west][inner sep=0.75pt]  [font=\small]  {$C_{i}$};
\draw (523.5,60.4) node [anchor=north west][inner sep=0.75pt]    {$\begin{bmatrix}
1\\
1\\
1
\end{bmatrix}$};
\draw (393.5,60.4) node [anchor=north west][inner sep=0.75pt]    {$\begin{bmatrix}
1\\
1\\
1
\end{bmatrix}$};
\draw (263.5,60.4) node [anchor=north west][inner sep=0.75pt]    {$\begin{bmatrix}
1\\
1\\
1
\end{bmatrix}$};

\end{tikzpicture}}
  \caption{
  Cost function evaluation from the median statistics following notations from \cref{fig:partitioning,fig:taskgraph-wait}. 
  Violet denotes receive-side waiting accrued on neighboring ranks due to late data originating from $r_i$ (i.e. $r^{out}_i$).
  \label{fig:cost} 
  }
\end{figure}
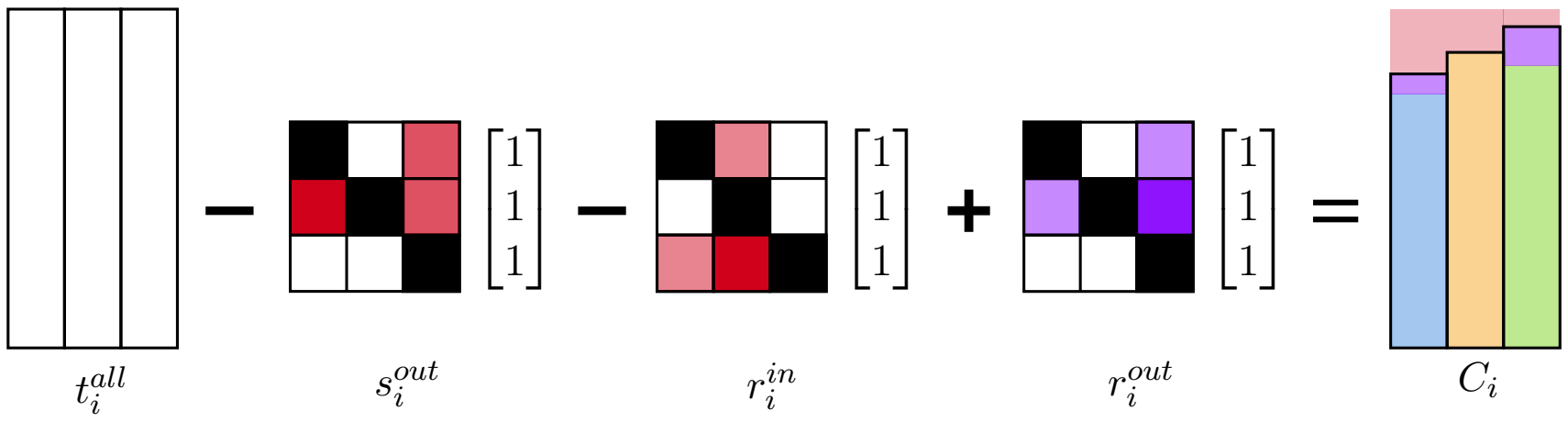

\subsubsection{Target element counts}
\label{sec:target}

Let $N_i$ be the current element count on rank $r_i$ and let $N_{\mathrm{tot}}=\sum_i N_i$.
Given the per-rank cost $C_i$ from \cref{eq:cost-def}, we define the real-valued target
\begin{equation}
  \widehat{N}_i
  = N_{\mathrm{tot}}\,
    \frac{N_i/C_i}{\sum_k N_k/C_k},
  \qquad C_i>0 \text{ on active ranks}.
  \label{eq:Nhat-def}
\end{equation}
We then deterministically map $\{\widehat{N}_i\}$ to integers $\{N_i^\star\}$ such that
$\sum_i N_i^\star=N_{\mathrm{tot}}$ by taking $N_i^\star=\lfloor \widehat{N}_i\rfloor$ and
distributing the remaining elements to ranks with the largest fractional partitions
(breaking ties stably by rank index). A concise implementation is given in Listing~\ref{code:target-counts}.
The update $\widehat{N}_i \propto N_i/C_i$ equalises the costs in one step when the cost of each rank is proportional to its element count, and it has no constant. Largest-remainder (Hamilton) rounding preserves $N_{\mathrm{tot}}$ and keeps each $N^\star_i$ within one element of $\widehat{N}_i$.

\begin{listing}[!tb]
\caption{Calculating target element counts from rank-local costs}
\label{code:target-counts}
\begin{MintedVerbatim}[commandchars=\\\{\}]
\PYG{k}{def}\PYG{+w}{ }\PYG{n+nf}{target\PYGZus{}counts}\PYG{p}{(}\PYG{n}{cost}\PYG{p}{,} \PYG{n}{ecounts}\PYG{p}{):}
    \PYG{n}{x} \PYG{o}{=} \PYG{n}{ecounts}\PYG{o}{.}\PYG{n}{sum}\PYG{p}{()} \PYG{o}{*} \PYG{p}{(}\PYG{n}{ecounts}\PYG{o}{/}\PYG{n}{cost}\PYG{p}{)} \PYG{o}{/} \PYG{p}{(}\PYG{n}{ecounts}\PYG{o}{/}\PYG{n}{cost}\PYG{p}{)}\PYG{o}{.}\PYG{n}{sum}\PYG{p}{()}
    \PYG{n}{m} \PYG{o}{=} \PYG{n}{floor}\PYG{p}{(}\PYG{n}{x}\PYG{p}{)}
    \PYG{n}{m}\PYG{p}{[}\PYG{n}{argsort}\PYG{p}{(}\PYG{o}{\PYGZhy{}}\PYG{p}{(}\PYG{n}{x} \PYG{o}{\PYGZhy{}} \PYG{n}{m}\PYG{p}{))[:} \PYG{p}{(}\PYG{n}{ecounts}\PYG{o}{.}\PYG{n}{sum}\PYG{p}{()} \PYG{o}{\PYGZhy{}} \PYG{n}{m}\PYG{o}{.}\PYG{n}{sum}\PYG{p}{())]]} \PYG{o}{+=} \PYG{l+m+mi}{1}
    \PYG{k}{return} \PYG{n}{m}
\end{MintedVerbatim}

\end{listing}

All requests passed to \texttt{waitall()} are created by \texttt{sendreq()} or \texttt{recvreq()} and registered in \texttt{req\_info}.
Each \texttt{Waitsome} interval (\texttt{b-a}) is split uniformly across the requests (\texttt{share}) that completed in that call.

\subsubsection{Enhancement: Online rank shuffling}
\label{sec:online-rank-shuffling}

The diffusion-based load balancing strategy operates locally on the preceding partitioning; repeated repartitioning may end up with a local optimum, where all ranks incur similar-but-high wait times. 
To escape a local optimum, we introduce a rank ``shuffling" strategy. %
This involves a sequential implementation of a rank-removal step (see \cref{sec:parts-reconfiguration}), an online load balancing step, and a rank-addition (see \cref{sec:parts-reconfiguration}). 
This controlled mechanism obviates excessive perturbation to the connectivity of the existing partitioning.

\subsection{Online implementation}

Following sensitivity analysis of the cost function distribution, the mean and standard error in mean were found to be insensitive to window length beyond 1000 \ac{rhs} evaluations across all tested cases. Thus, the smallest such window, 1000 \ac{rhs} evaluations (250 \ac{rk4} steps), was used.
Load balancing was performed every 2000 time steps (8000 \ac{rhs} evaluations with \ac{rk4}). The interval must exceed one full window, so that every sample comes from the current partitioning; beyond that it trades overhead against responsiveness, and the overhead is reported in \cref{sec:c3900-rk45}.
Additionally, while most simulation setups reached to a converged partitioning within the first 10 load balancing steps, the enabling of rank-shuffling enhancement resulted in a significant performance improvement. 
Since this improvement is intermittent and unpredictable, 100 load balancing steps were performed to capture this improvement.
The 100 steps are an exploration budget, not a tuned constant: at one load balancing step per 2000 time steps they span the \num{200000} time steps of the fixed time-step runs.

\subsubsection{Testing strategy}
\label{sec:online-implementation}

Online load balancing was run on the C3900 case across a GPU+CPU and a Mixed GPU setup on three clusters with online load-balancing enabled, using $\pi^C$ obtained from results of \cref{sec:offline-implementation} as the initial partition.
Part-shuffling was toggled to compare its effects on the resulting best partition $\pi^{best}$.
A brief description of the simulation setups on the clusters is provided in \cref{tab:cluster-setups}.
\begin{table}[!htbp]
    \centering
        \caption{Cluster setups for the C3900 case}
    \label{tab:cluster-setups}
    \resizebox{\linewidth}{!}{%
    \begin{tabular}{cccc} \toprule
         \textbf{Property}   & \textbf{G4C44} & \textbf{A2G3} & \textbf{G2H2} \\ \midrule
         Cluster             & Launch                                                           & Grace                                                        & Vista \\
         Devices             & \shortstack{$2\times$ AMD Genoa 9654 \\ + $4\times$ NVIDIA A30}  & \shortstack{$2\times$ NVIDIA A100 \\ + $3\times$ NVIDIA A40} & \shortstack{$2\times$ NVIDIA Grace CPU \\ + $2\times$ NVIDIA Hopper GPU} \\
         Per rank & 1 GPU or 8 CPU cores                                             & 1 GPU                                                        & 1 GPU or 70 CPU cores \\
         GPU-CPU binding     & 8 CPU cores                                                      & 1 CPU core                                                   & 2 CPU cores \\
         Ranks               & 48                                                               & 5                                                            & 4 \\
         Nodes               & 2                                                                & 2                                                            & 2 \\ \bottomrule
    \end{tabular}%
    }
\end{table}
For comparison, two other partitions were created with the METIS partitioner: $\pi^M_{o}$ created with equal per-device weights and equal element type weights, and $\pi^M_{\mathrm{BW}}$ with per-device weights equal to the respective memory bandwidths (see \cref{tab:baselines}) and per element type weights set to $$\text{hex}:\text{pyr}:\text{tet}=3:2:1,$$ following recommendations from \citet{Witherden2015}.
These weights serve only the comparison baseline; the online method uses neither.
The $\pi^M_o$ partitioning was used to run the online load balancing with diffusion, METIS, and SCOTCH repartitioning. 
To contrast the performance of the diffusion-based online repartitioner, the diffusion algorithm was replaced with METIS and SCOTCH partitioners with the same settings that PyFR used to partition the mesh in an offline setting, starting with an initial equal weights assigned per device and per element type. 

\begin{figure}[!htbp]
    \centering
    \newcommand{\BestTime}{100}
\newcommand{\BestPerf}{10.35}
\newcommand{\BasePerf}{3.46}
\newcommand{\Perf}{(\BestPerf*\BestTime/(\thisrow{others}))}

\begin{tikzpicture}
    \begin{axis}[name=mainax,
        grid=none, tick label style={font=\footnotesize}, tick align=outside,
        legend cell align={left}, legend style={font=\scriptsize, at={(0.50,0.02)}, anchor=south}, legend columns=3,
        width=5in,  xlabel={Load balancing steps},           xmode=linear, xmin=0, xmax=20, xtick={0,5,10,15,20}, xticklabels={0,25,50,75,100}, x label style={font=\footnotesize}, axis x line=bottom, 
        height=3in, ylabel={Performance (GDoF/s)}, ymode=linear, ymin=0, ymax=\BestPerf*1.15,                                         y label style={font=\footnotesize}, axis y line=left, 
        axis y line=left, axis line style={-}, y axis line style={-},
        ]

        \addplot[gray,  thick, dashed, domain=0:20                                                           ] {\BasePerf}; \addlegendentry{Baseline: \BasePerf~GDoF/s}
        \addplot+[Set1-E, thick, mark=*, mark size=1pt, mark options={draw=Set1-E}] table[col sep=comma, x=tcurr, y expr={\Perf}, ]{data-plots-Launch-D-R-noshuffle-lb_walltimes.tex}; \addlegendentry{Diffusion $\ $}
        \addplot[Set1-A, thick, domain=\pgfkeysvalueof{/pgfplots/xmin}:\pgfkeysvalueof{/pgfplots/xmax}] {7.78}; \addlegendentry{Offline ($\pi^M_{BW}$)$\ $}

        \addplot[black, thick,         domain=\pgfkeysvalueof{/pgfplots/xmin}:\pgfkeysvalueof{/pgfplots/xmax}] {\BestPerf}; \addlegendentry{Target:   \BestPerf~GDoF/s}
        \addplot+[Set1-B, thin , mark=*, mark size=1pt, mark options={draw=Set1-B}] table[col sep=comma, x=tcurr, y expr={\Perf}, ]{data-plots-Launch-D-R-lb_walltimes.tex};           \addlegendentry{Diffusion + Shuffle $\ $}

    \end{axis}
\end{tikzpicture}
    \caption{\label{fig:Launch-perf-all}
      Online-load balancing with $\pi^C$ baseline partitioning for the C3900 case over a G4C44 setup with \acs{rk4} time-stepper.}
\end{figure}
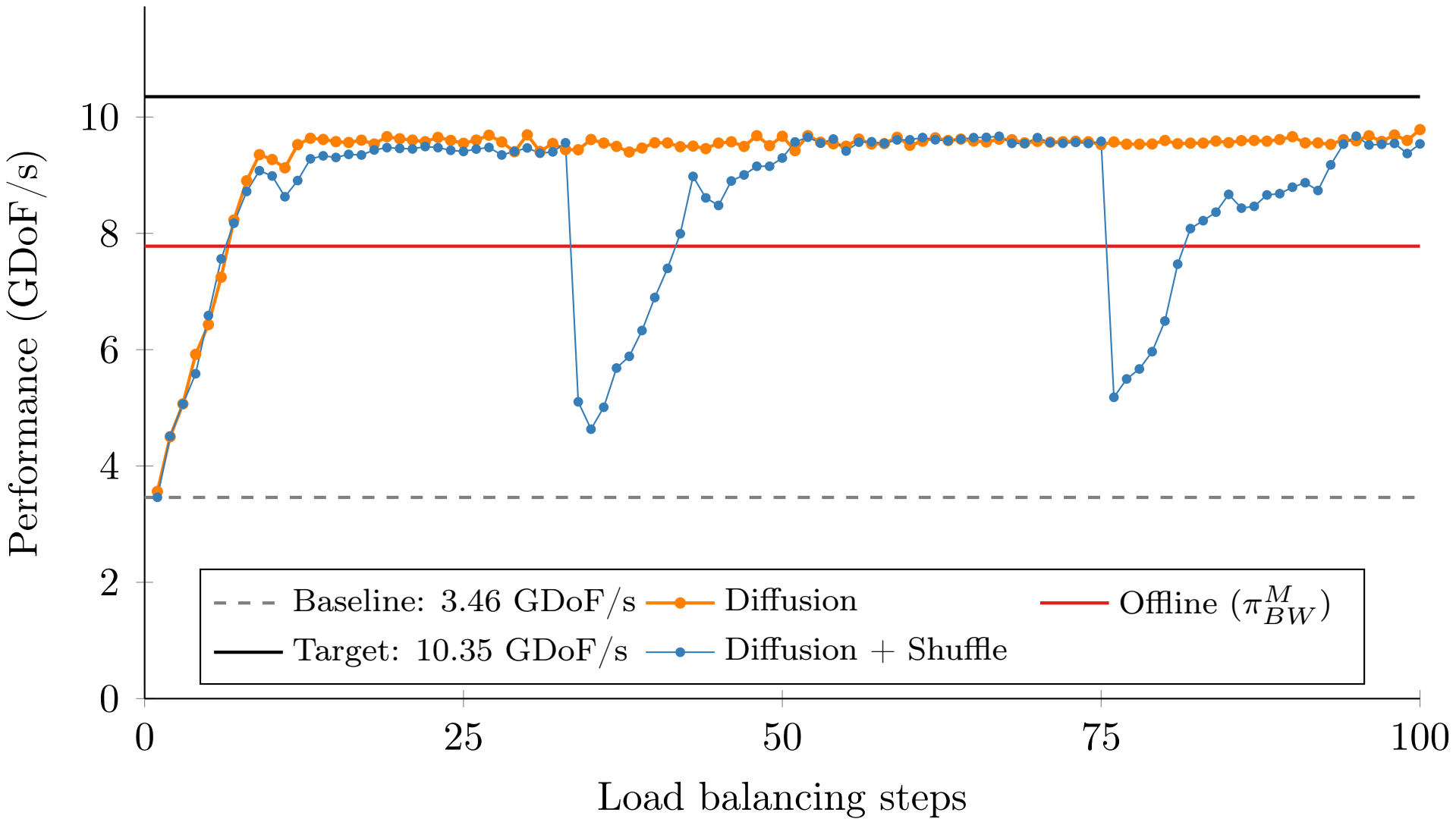 

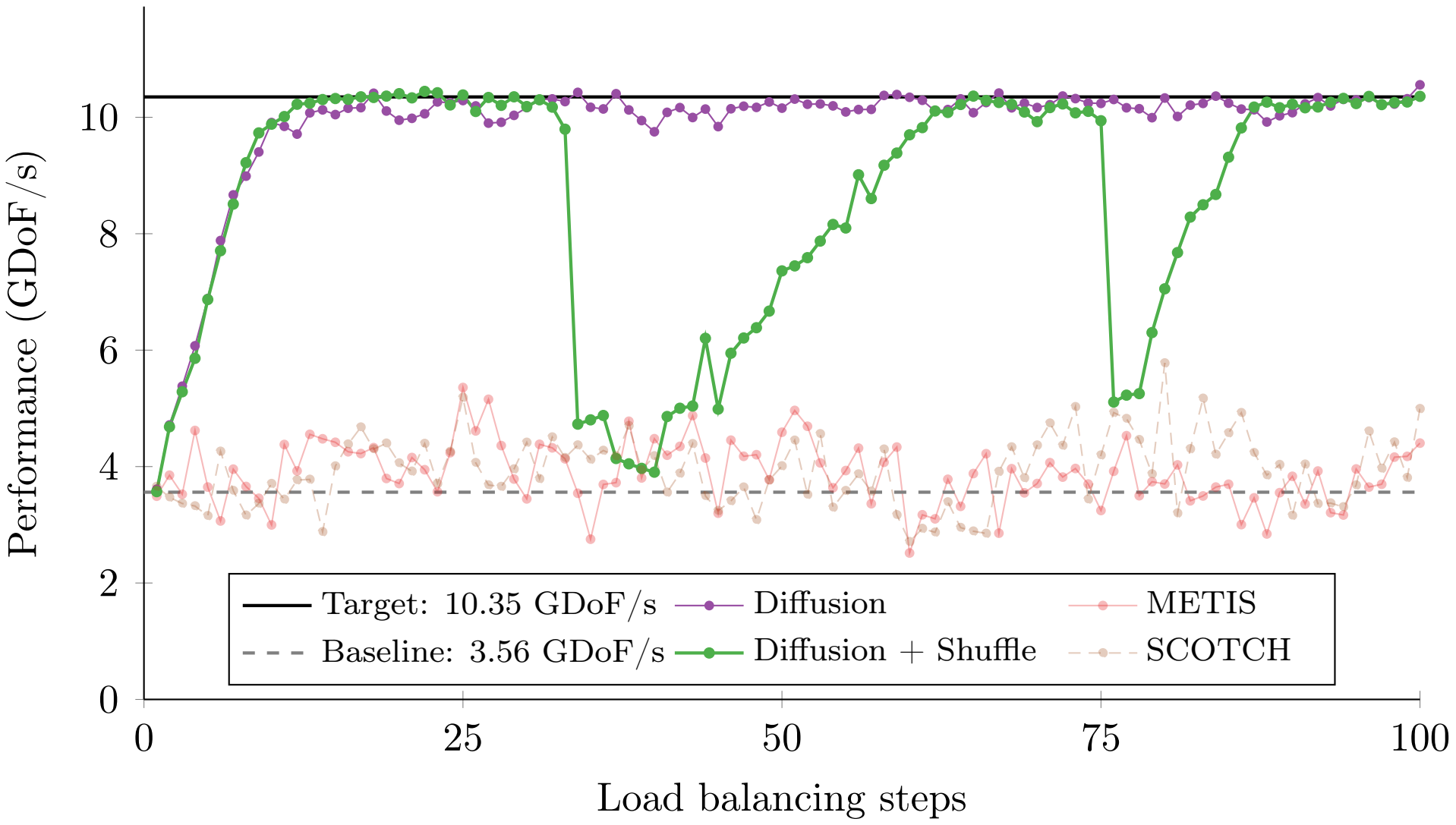
\begin{figure}[!htbp]
    \centering
    \newcommand{\BestTime}{100}
\newcommand{\BestPerf}{10.35}
\newcommand{\BasePerf}{3.56}
\newcommand{\Perf}{(\BestPerf*\BestTime/(\thisrow{others}))}

\begin{tikzpicture}
    \begin{axis}[grid=none, tick label style={font=\footnotesize}, tick align=outside,
        legend cell align={left}, legend style={font=\scriptsize, at={(0.50,0.02)}, anchor=south}, legend columns=3,
        width=5in,  xlabel={Load balancing steps},           xmode=linear, xmin=0, xmax=20, xtick={0,5,10,15,20}, xticklabels={0,25,50,75,100}, x label style={font=\footnotesize}, axis x line=bottom, 
        height=3in, ylabel={Performance (GDoF/s)}, ymode=linear, ymin=0, ymax=\BestPerf*1.15,                                         y label style={font=\footnotesize}, axis y line=left, 
        axis y line=left, axis line style={-}, y axis line style={-},
        ]

        \addplot[black, thick, domain=0:20] {\BestPerf}; \addlegendentry{Target: \BestPerf~GDoF/s}
        \addplot+[Set1-D, thin , mark=*, mark size=1pt, mark options={draw=Set1-D}] table[col sep=comma, x=tcurr, y expr={\Perf}, ]{data-plots-Launch-D-M-noshuffle-lb_walltimes.tex}; \addlegendentry{Diffusion $\ $}        
        \addplot+[Set1-A, thin , mark=*, mark size=1pt, opacity=0.3, mark options={draw=Set1-A}] table[col sep=comma, x=tcurr, y expr={\Perf}, ]{data-plots-Launch-M-M-lb_walltimes.tex};           \addlegendentry{METIS $\ $}

        \addplot[gray, thick, dashed, domain=0:20] {\BasePerf}; \addlegendentry{Baseline: \BasePerf~GDoF/s}
        \addplot+[Set1-C, thick, mark=*, mark size=1pt, mark options={draw=Set1-C}] table[col sep=comma, x=tcurr, y expr={\Perf}, ]{data-plots-Launch-D-M-lb_walltimes.tex};           \addlegendentry{Diffusion + Shuffle $\ $}
        \addplot+[Set1-G, thin , mark=*, mark size=1pt, opacity=0.3, mark options={draw=Set1-G}] table[col sep=comma, x=tcurr, y expr={\Perf}, ]{data-plots-Launch-S-M-lb_walltimes.tex};           \addlegendentry{SCOTCH $\ $}

    \end{axis}
\end{tikzpicture}
    \caption{\label{fig:Launch-perf-all2}
      Online-load balancing with $\pi^M_{o}$ baseline partitioning for the C3900 case over a G4C44 setup with \acs{rk4} time-stepper.}
\end{figure} 

\begin{figure}[!htbp]
    \centering
    \newcommand{\BestTime}{160}
\newcommand{\BestPerf}{6.46}
\newcommand{\BasePerf}{2.23}
\newcommand{\Perf}{(\BestPerf*\BestTime/(\thisrow{others}))}

\begin{tikzpicture}
    \begin{axis}[grid=none, tick label style={font=\footnotesize}, axis line style={-}, tick align=outside,
    width=5in,  xlabel={Load balancing steps},           xmode=linear, xmin=0, xmax=20, xtick={0,5,10,15,20}, xticklabels={0,25,50,75,100}, x label style={font=\footnotesize}, axis x line=bottom, 
    height=3in, ylabel={Performance (GDoF/s)}, ymode=linear, ymin=0, ymax=\BestPerf*1.2,                                          y label style={font=\footnotesize}, axis y line=left, 
    legend cell align={left}, legend style={font=\scriptsize, at={(0.50,0.02)}, anchor=south}, legend columns=3,
        ]
        
        \addplot[gray, thick, dashed, domain=0:20] {\BasePerf}; \addlegendentry{Baseline: \BasePerf~GDoF/s}
        \addplot+[Set1-B, thin , mark=*, mark size=1pt, mark options={draw=Set1-B}] table[col sep=comma, x=tcurr, y expr={\Perf}, ]{data-plots-Grace-D-R-noshuffle-lb_walltimes.tex};           \addlegendentry{Diffusion}
        \addplot[Set1-A, thick, domain=0:20] {5.38}; \addlegendentry{Offline ($\pi^M_{BW}$)$\ $}
        \addplot[black, thick, domain=0:20] {\BestPerf}; \addlegendentry{Target: \BestPerf~GDoF/s}
        \addplot+[Set1-E, thick, mark=*, mark size=1pt, mark options={draw=Set1-E}] table[col sep=comma, x=tcurr, y expr={\Perf}, ]{data-plots-Grace-D-R-lb_walltimes2.tex}; \addlegendentry{Diffusion + Shuffle}

    \end{axis}

\end{tikzpicture}
    \caption{\label{fig:Grace-perf-all}
      Online-load balancing with $\pi^C$ baseline partitioning for the C3900 case over an A2G3 setup with \acs{rk4} time-stepper.}
\end{figure}
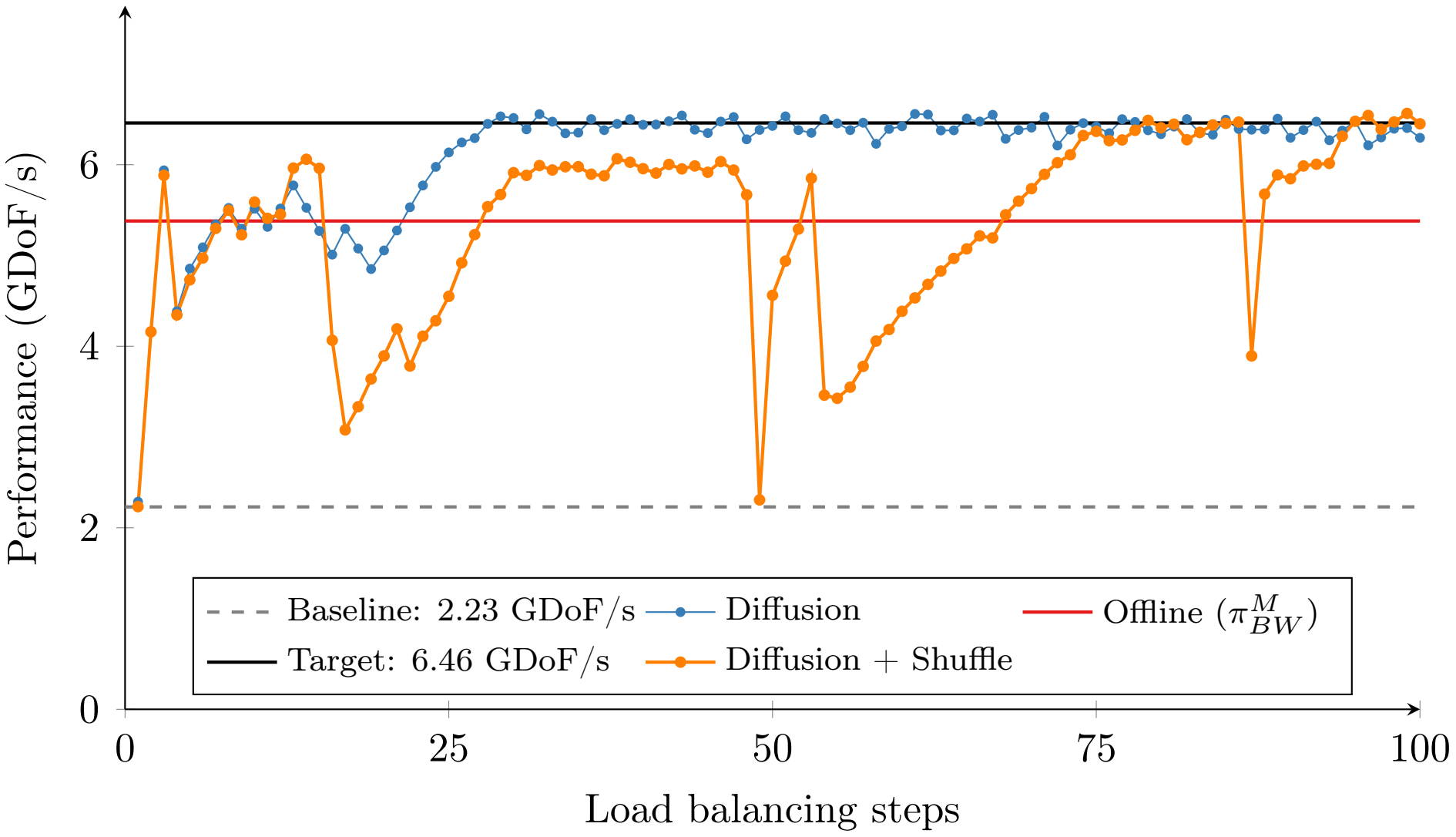 

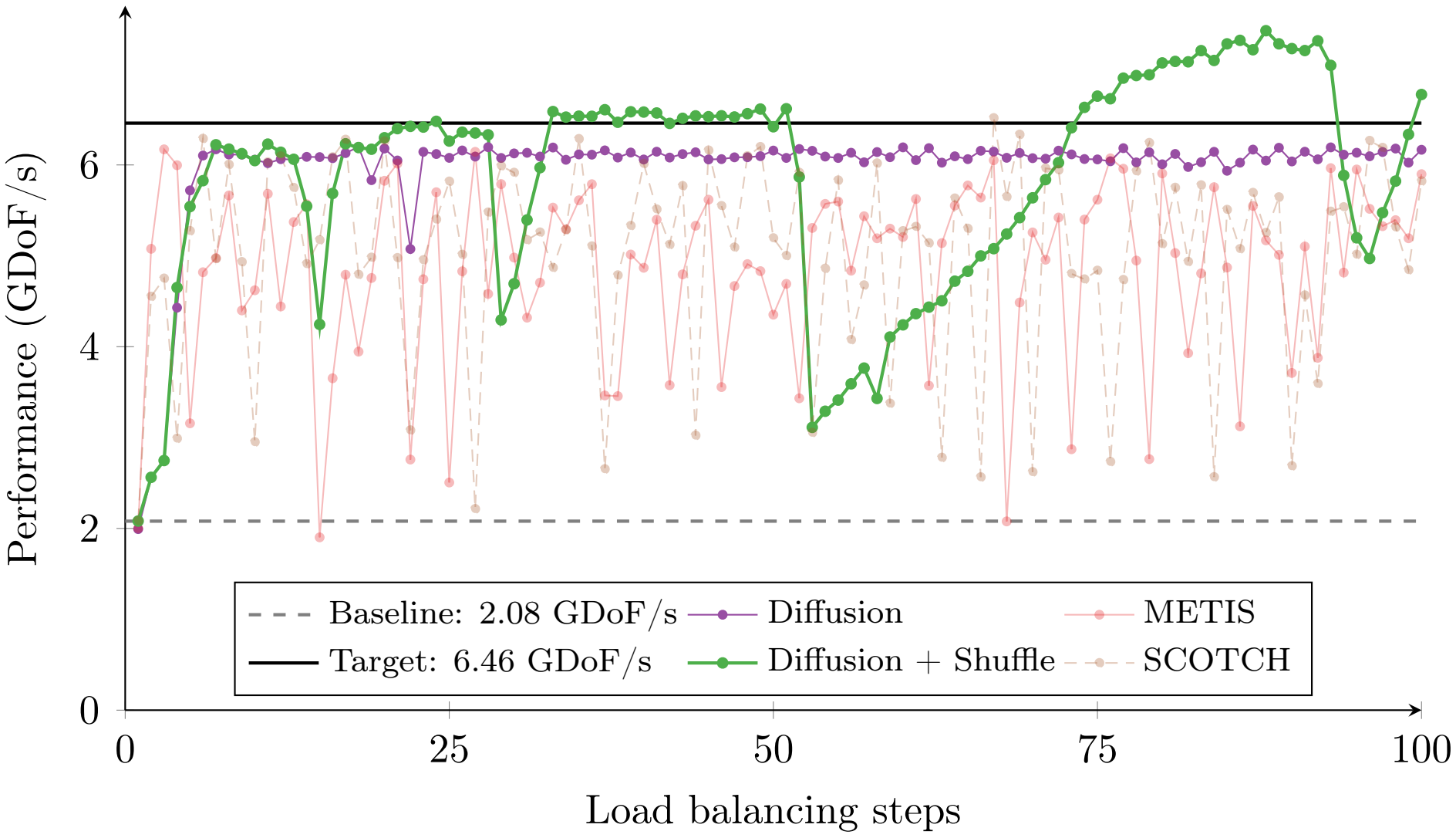
\begin{figure}[!htbp]
    \centering
    \newcommand{\BestTime}{160}
\newcommand{\BestPerf}{6.46}
\newcommand{\BasePerf}{2.08}
\newcommand{\Perf}{(\BestPerf*\BestTime/(\thisrow{others}))}

\begin{tikzpicture}
    \begin{axis}[grid=none, tick label style={font=\footnotesize}, axis line style={-}, tick align=outside,
    width=5in,  xlabel={Load balancing steps},           xmode=linear, xmin=0, xmax=20, xtick={0,5,10,15,20}, xticklabels={0,25,50,75,100}, x label style={font=\footnotesize}, axis x line=bottom, 
    height=3in, ylabel={Performance (GDoF/s)}, ymode=linear, ymin=0, ymax=\BestPerf*1.2,                                          y label style={font=\footnotesize}, axis y line=left, 
    legend cell align={left}, legend style={font=\scriptsize, at={(0.50,0.02)}, anchor=south}, legend columns=3,
        ]
        
        \addplot[gray, thick, dashed, domain=0:20] {\BasePerf}; \addlegendentry{Baseline: \BasePerf~GDoF/s}
        \addplot+[Set1-D, thin , mark=*, mark size=1pt, mark options={draw=Set1-D}] table[col sep=comma, x=tcurr, y expr={\Perf}, ]{data-plots-Grace-D-M-noshuffle-lb_walltimes.tex}; \addlegendentry{Diffusion}
        \addplot+[Set1-A, thin , mark=*, mark size=1pt, opacity=0.3, mark options={draw=Set1-A}] table[col sep=comma, x=tcurr, y expr={\Perf}, ]{data-plots-Grace-M-M-lb_walltimes.tex}; \addlegendentry{METIS}

        \addplot[black, thick, domain=0:20] {\BestPerf}; \addlegendentry{Target: \BestPerf~GDoF/s}
        \addplot+[Set1-C, thick, mark=*, mark size=1pt, mark options={draw=Set1-C}] table[col sep=comma, x=tcurr, y expr={\Perf}, ]{data-plots-Grace-D-M-lb_walltimes.tex};           \addlegendentry{Diffusion + Shuffle}
        \addplot+[Set1-G, thin , mark=*, mark size=1pt, opacity=0.3, mark options={draw=Set1-G}] table[col sep=comma, x=tcurr, y expr={\Perf}, ]{data-plots-Grace-S-M-lb_walltimes.tex}; \addlegendentry{SCOTCH}

    \end{axis}

\end{tikzpicture}
    \caption{\label{fig:Grace-perf-all2}
      Online-load balancing with $\pi^M_{o}$ baseline partitioning for the C3900 case over an A2G3 setup with \acs{rk4} time-stepper.}
\end{figure}

\begin{figure}[!htbp]
    \centering
    \newcommand{\BestTime}{93.265}
\newcommand{\BestPerf}{11.132}
\newcommand{\BasePerf}{1.169}
\newcommand{\Perf}{(\BestPerf*\BestTime/(\thisrow{others}))}

\begin{tikzpicture}
    \begin{axis}[name=mainax,
        grid=none, tick label style={font=\footnotesize}, tick align=outside,
        legend cell align={left}, legend style={font=\scriptsize, at={(0.50,0.02)}, anchor=south}, legend columns=3,
        width=5in,  xlabel={Load balancing steps},           xmode=linear, xmin=0, xmax=20, xtick={0,5,10,15,20}, xticklabels={0,25,50,75,100}, x label style={font=\footnotesize}, axis x line=bottom,
        height=3in, ylabel={Performance (GDoF/s)}, ymode=linear, ymin=0, ymax=15,                                         y label style={font=\footnotesize}, axis y line=left,
        axis y line=left, axis line style={-}, y axis line style={-},
        ]

        \addplot[gray,  thick, dashed, domain=0:20                                                           ] {\BasePerf}; \addlegendentry{Baseline: \BasePerf~GDoF/s}
        \addplot+[Set1-E, thick, mark=*, mark size=1pt, mark options={draw=Set1-E}] table[col sep=comma, x=tcurr, y expr={\Perf}, ]{data-plots-Vista-D-R-noshuffle-lb_walltimes.tex}; \addlegendentry{Diffusion $\ $}
        \addplot[Set1-A, thick, domain=\pgfkeysvalueof{/pgfplots/xmin}:\pgfkeysvalueof{/pgfplots/xmax}] {10.466}; \addlegendentry{Offline ($\pi^M_{BW}$)$\ $}

        \addplot[black, thick,         domain=\pgfkeysvalueof{/pgfplots/xmin}:\pgfkeysvalueof{/pgfplots/xmax}] {\BestPerf}; \addlegendentry{Target:   \BestPerf~GDoF/s}
        \addplot+[Set1-B, thin , mark=*, mark size=1pt, mark options={draw=Set1-B}] table[col sep=comma, x=tcurr, y expr={\Perf}, ]{data-plots-Vista-D-R-lb_walltimes.tex};           \addlegendentry{Diffusion + Shuffle $\ $}

    \end{axis}
\end{tikzpicture}
    \caption{\label{fig:Vista-perf-all}
      Online-load balancing with $\pi^C$ baseline partitioning for the C3900 case over an G2H2 setup with \acs{rk4} time-stepper.}
\end{figure}
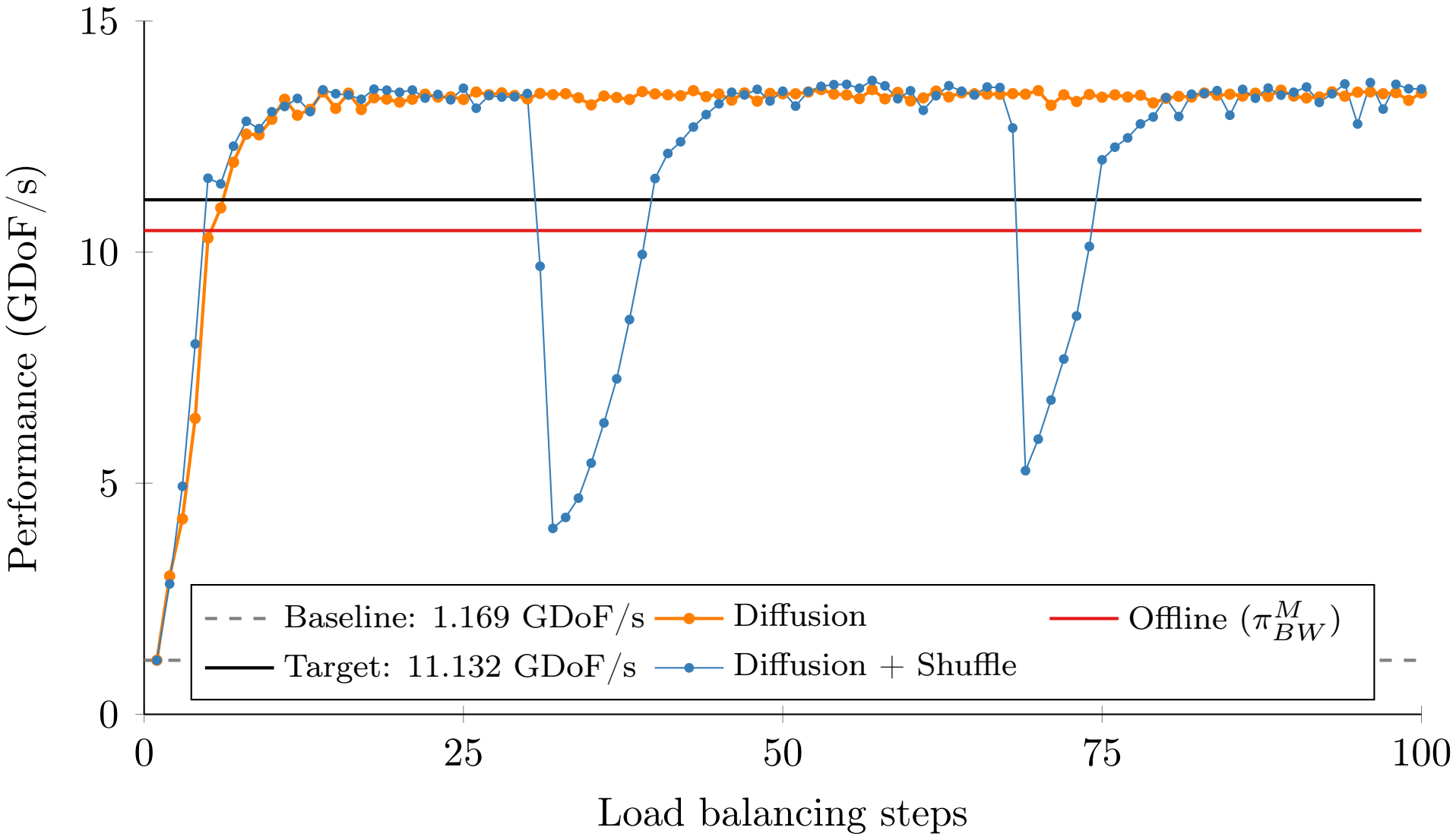 

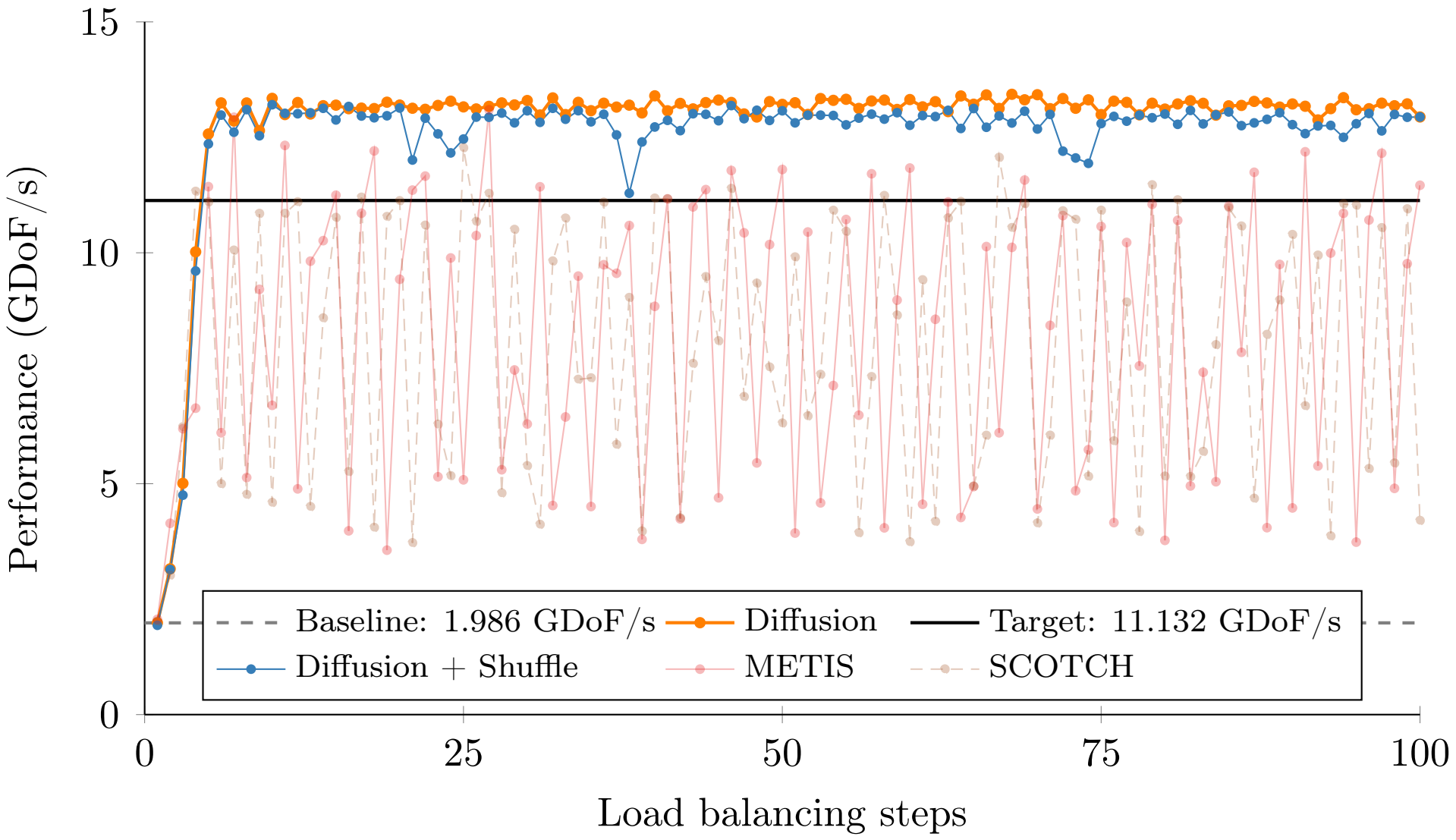
\begin{figure}[!htbp]
    \centering
    \newcommand{\BestTime}{93.265}
\newcommand{\BestPerf}{11.132}
\newcommand{\BasePerf}{1.986}
\newcommand{\Perf}{(\BestPerf*\BestTime/(\thisrow{others}))}

\begin{tikzpicture}
    \begin{axis}[name=mainax,
        grid=none, tick label style={font=\footnotesize}, tick align=outside,
        legend cell align={left}, legend style={font=\scriptsize, at={(0.50,0.02)}, anchor=south}, legend columns=3,
        width=5in,  xlabel={Load balancing steps},           xmode=linear, xmin=0, xmax=20, xtick={0,5,10,15,20}, xticklabels={0,25,50,75,100}, x label style={font=\footnotesize}, axis x line=bottom,
        height=3in, ylabel={Performance (GDoF/s)}, ymode=linear, ymin=0, ymax=15,                                         y label style={font=\footnotesize}, axis y line=left,
        axis y line=left, axis line style={-}, y axis line style={-},
        ]

        \addplot[gray,  thick, dashed, domain=0:20                                                           ] {\BasePerf}; \addlegendentry{Baseline: \BasePerf~GDoF/s}
        \addplot+[Set1-E, thick, mark=*, mark size=1pt, mark options={draw=Set1-E}] table[col sep=comma, x=tcurr, y expr={\Perf}, ]{data-plots-Vista-D-M-noshuffle-lb_walltimes.tex}; \addlegendentry{Diffusion $\ $}

        \addplot[black, thick,         domain=\pgfkeysvalueof{/pgfplots/xmin}:\pgfkeysvalueof{/pgfplots/xmax}] {\BestPerf}; \addlegendentry{Target:   \BestPerf~GDoF/s}
        \addplot+[Set1-B, thin , mark=*, mark size=1pt, mark options={draw=Set1-B}] table[col sep=comma, x=tcurr, y expr={\Perf}, ]{data-plots-Vista-D-M-lb_walltimes.tex};           \addlegendentry{Diffusion + Shuffle $\ $}

        \addplot+[Set1-A, thin, mark=*, mark size=1pt, opacity=0.3, mark options={draw=Set1-A}] table[col sep=comma, x=tcurr, y expr={\Perf}, ]{data-plots-Vista-M-M-lb_walltimes.tex}; \addlegendentry{METIS $\ $}
        \addplot+[Set1-G, thin, mark=*, mark size=1pt, opacity=0.3, mark options={draw=Set1-G}] table[col sep=comma, x=tcurr, y expr={\Perf}, ]{data-plots-Vista-S-M-lb_walltimes.tex}; \addlegendentry{SCOTCH $\ $}

    \end{axis}
\end{tikzpicture}
    \caption{\label{fig:Vista-perf-all2}
      Online-load balancing with $\pi^M_{o}$ baseline partitioning for the C3900 case over an G2H2 setup with \acs{rk4} time-stepper.}
\end{figure}

\begin{figure}[!htbp]
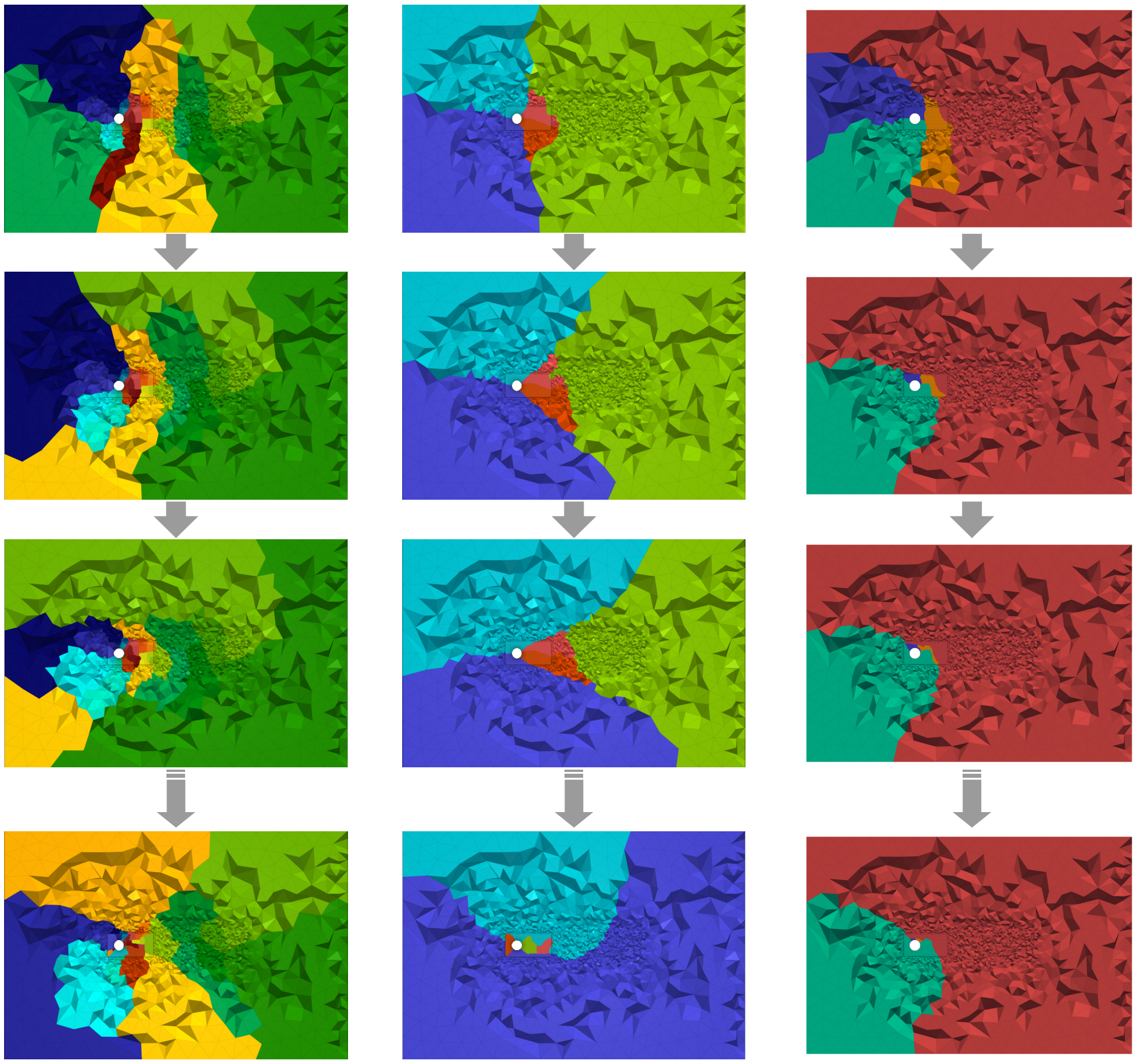

  \centering
  \subfloat[G4C44 \label{fig:GAM}]{\resizebox{0.33\linewidth}{!}{\input{screenshots-Launch-M}}}
  \subfloat[A2G3 \label{fig:gaM}]{\resizebox{0.33\linewidth}{!}{\input{screenshots-Grace-M}}}
  \subfloat[G2H2 \label{fig:ghM}]{\resizebox{0.33\linewidth}{!}{\input{screenshots-Vista-M}}}
  \caption{\label{fig:g4c44-load-balancing-crinkles} 
  Online diffusion-based load balancing with METIS initial partitioning ($\pi^M_o \rightarrow \pi_1 \rightarrow \pi_2 \longrightarrow \pi^{best}$). 
  The partitioning at each iteration is depicted with a crinkle cut of the three-dimensional mesh perpendicular to cylinder axis at $(0,0,1)$. A rainbow-desaturated color code was adopted to denote elements in each partition in Paraview.}
\end{figure}

\Cref{fig:Launch-perf-all,fig:Launch-perf-all2,fig:Grace-perf-all,fig:Grace-perf-all2,fig:Vista-perf-all,fig:Vista-perf-all2} show that the online load balancing starts from a non-performant partitioning --- $\sim3.5~GDoF/s$ on G4C44 against a $\sim10.35~GDoF/s$ target, $\sim2.1~GDoF/s$ on A2G3 against a $\sim6.46~GDoF/s$ target, and $\sim1.2-2.0~GDoF/s$ on G2H2 against a $\sim11.13~GDoF/s$ target --- and improves performance within the first ten load-balancing steps.
The corresponding evolution of the partitioning across all three setups is shown in \cref{fig:g4c44-load-balancing-crinkles}.

\subsubsection{Performing complete simulation}
\label{sec:c3900-rk45}

\begin{figure}[!htbp]
  \centering
  \addtocounter{subfigure}{-1}
  \subfloat{\begin{tikzpicture}
\begin{axis}[hide axis, xmin=0, xmax=1, ymin=0, ymax=1,
                        width=2.5in, height=1in,
              legend style={font=\footnotesize,
                            legend columns=-1,
                            draw=none},
            ]

\addlegendimage{area legend, fill=Set1-C, draw=none}; \addlegendentry{Progress$\ \ \ $}
\addlegendimage{area legend, fill=Set1-A, draw=none}; \addlegendentry{Reinitialisation$\ \ \ $}
\addlegendimage{area legend, fill=Set1-B, draw=none}; \addlegendentry{Load balancing$\ \ \ $}

\end{axis}
\end{tikzpicture}}\\[0.6ex]
  \subfloat[\label{fig:g4c44-rk45-progress} G4C44: Profile] {\newcommand{\tsteps}{2000*\coordindex/1e5}

\begin{tikzpicture}
    \begin{axis}[grid=none, tick label style={font=\footnotesize}, axis line style={-latex}, tick align=outside,
        width=2in,  xlabel={Time-steps ($/10^5$)},                           xmode=linear, xmin=0, xmax=14.5, xtick={0,4,8,12}, xticklabels={0,4,8,12}, x label style={font=\footnotesize}, axis x line=bottom, 
        height=2in, ylabel={Cost per LB step (seconds)}, ymode=linear, ymin=0,ymax=425,                                                      y label style={font=\footnotesize}, axis y line=left, 
        legend cell align={left}, legend style={font=\scriptsize, at={(0.98,0.02)}, anchor=south east}, legend columns=1,
        ]
        
        \addplot+[Set1-C, thick, mark=*, mark size=0.5pt, mark options={draw=Set1-C}] table[col sep=comma, x expr=\tsteps, y=others,  ]{data-plots-Launch-RK45-lb_walltimes.tex};
        \addplot+[Set1-B, thick, mark=*, mark size=0.5pt, mark options={draw=Set1-B}] table[col sep=comma, x expr=\tsteps, y=iterate, ]{data-plots-Launch-RK45-lb_walltimes.tex};
        \addplot+[Set1-A, thick, mark=*, mark size=0.5pt, mark options={draw=Set1-A}] table[col sep=comma, x expr=\tsteps, y=reinit,  ]{data-plots-Launch-RK45-lb_walltimes.tex};
    \end{axis}

\end{tikzpicture}}
  \subfloat[\label{fig:a2g3-rk45-progress} A2G3: Profile] {\newcommand{\tsteps}{2000*\coordindex/1e5}

\begin{tikzpicture}
    \begin{axis}[grid=none, tick label style={font=\footnotesize}, axis line style={-latex}, tick align=outside,
        width=2in,  xlabel={Time-steps ($/10^5$)}, xmode=linear, xmin=0, xmax=14.5, xtick={0,4,8,12}, xticklabels={0,4,8,12}, x label style={font=\footnotesize}, axis x line=bottom, 
        height=2in, ylabel={}, ymode=linear, ymin=0, ymax=425,          yticklabels={},                                           y label style={font=\footnotesize}, axis y line=left, 
        legend cell align={left}, legend style={font=\scriptsize, at={(0.98,0.02)}, anchor=south east}, legend columns=1,
        ]
        
        \addplot+[Set1-C, thick, mark=*, mark size=0.5pt, mark options={draw=Set1-C}] table[col sep=comma, x expr=\tsteps, y=others,  ]{data-plots-Grace-RK45-lb_walltimes.tex};
        \addplot+[Set1-B, thick, mark=*, mark size=0.5pt, mark options={draw=Set1-B}] table[col sep=comma, x expr=\tsteps, y=iterate, ]{data-plots-Grace-RK45-lb_walltimes.tex};
        \addplot+[Set1-A, thick, mark=*, mark size=0.5pt, mark options={draw=Set1-A}] table[col sep=comma, x expr=\tsteps, y=reinit,  ]{data-plots-Grace-RK45-lb_walltimes.tex};
    \end{axis}

\end{tikzpicture}}
  \subfloat[\label{fig:g2h2-rk45-progress} G2H2: Profile] {\newcommand{\tsteps}{2000*\coordindex/1e5}

\begin{tikzpicture}
    \begin{axis}[grid=none, tick label style={font=\footnotesize}, axis line style={-latex}, tick align=outside,
        width=2in,  xlabel={Time-steps ($/10^5$)},                           xmode=linear, xmin=0, xmax=14.5, xtick={0,4,8,12}, xticklabels={0,4,8,12}, x label style={font=\footnotesize}, axis x line=bottom,
        height=2in, ylabel={}, ymode=linear, ymin=0, ymax=425,              yticklabels={},                                       y label style={font=\footnotesize}, axis y line=left, 
        legend cell align={left}, legend style={font=\scriptsize, at={(0.98,0.02)}, anchor=south east}, legend columns=1,
        ]

        \addplot+[Set1-C, thick, mark=*, mark size=0.5pt, mark options={draw=Set1-C}] table[col sep=comma, x expr=\tsteps, y=others,  ]{data-plots-Vista-RK45-v2-lb_walltimes.tex};
        \addplot+[Set1-B, thick, mark=*, mark size=0.5pt, mark options={draw=Set1-B}] table[col sep=comma, x expr=\tsteps, y=iterate, ]{data-plots-Vista-RK45-v2-lb_walltimes.tex};
        \addplot+[Set1-A, thick, mark=*, mark size=0.5pt, mark options={draw=Set1-A}] table[col sep=comma, x expr=\tsteps, y=reinit,  ]{data-plots-Vista-RK45-v2-lb_walltimes.tex};
    \end{axis}

\end{tikzpicture}}\\[0.6ex]
  \subfloat[\label{fig:bars-rk45} Total wall-time comparison] {\begin{tikzpicture}
\begin{axis}[
    axis line style={latex-latex},
    axis y line=left,
    y dir=reverse, ytick=data,
    symbolic y coords={G4C44-baseline,    G4C44-online,       A2G3-baseline,    A2G3-online,        G2H2-baseline,    G2H2-online},
    yticklabels={     {Baseline G4C44}, {Online LB G4C44}, {Baseline A2G3}, {Online LB A2G3}, {Baseline G2H2}, {Online LB G2H2} },
    yticklabel style={align=right, font=\scriptsize},
    bar width=14pt, enlarge y limits=0.12,
    width=5in,
    height=2.6in,
    axis x line=bottom,
    xtick={0,50,100,150},
    xmin=0, xmax=190,
    xlabel={Wall-time (hours)},
    xbar stacked,
    xticklabel style={font=\footnotesize},
    xlabel     style={font=\footnotesize},
    ymajorgrids=false,
    xmajorgrids=false,
    axis line style={black},
    grid style={black!12},
    every axis plot/.append style={draw opacity=0, fill opacity=1},
]

\addplot[fill=Set1-C, draw=none] coordinates{(79.22,G4C44-baseline) (0,G4C44-online)     (119.86,A2G3-baseline) (0,A2G3-online)     (181.65,G2H2-baseline) (0,G2H2-online)     }; %
\addplot[fill=Set1-C, draw=none] coordinates{(0,G4C44-baseline)     (30.94,G4C44-online) (0,A2G3-baseline)      (40.57,A2G3-online) (0,G2H2-baseline)      (22.0278,G2H2-online)}; %
\addplot[fill=Set1-A, draw=none] coordinates{(0,G4C44-baseline)     (1.32,G4C44-online)  (0,A2G3-baseline)      (2.39,A2G3-online)  (0,G2H2-baseline)      (1.3235,G2H2-online) }; %
\addplot[fill=Set1-B, draw=none] coordinates{(0,G4C44-baseline)     (0.72,G4C44-online)  (0,A2G3-baseline)      (0.37,A2G3-online)  (0,G2H2-baseline)      (0.2034,G2H2-online) }; %

\end{axis}
\end{tikzpicture}}\\[0.6ex]
  \caption{\label{fig:online-progress-rk45} 
    Complete online load balancing simulation with adaptive \acs{rk45} time-stepper enabled. 
    100 load balancing steps are performed across \num{200000} time steps ($\sim70$ time-units), following which $\pi^{best}$ is chosen for the remainder of the simulation.}
\end{figure}
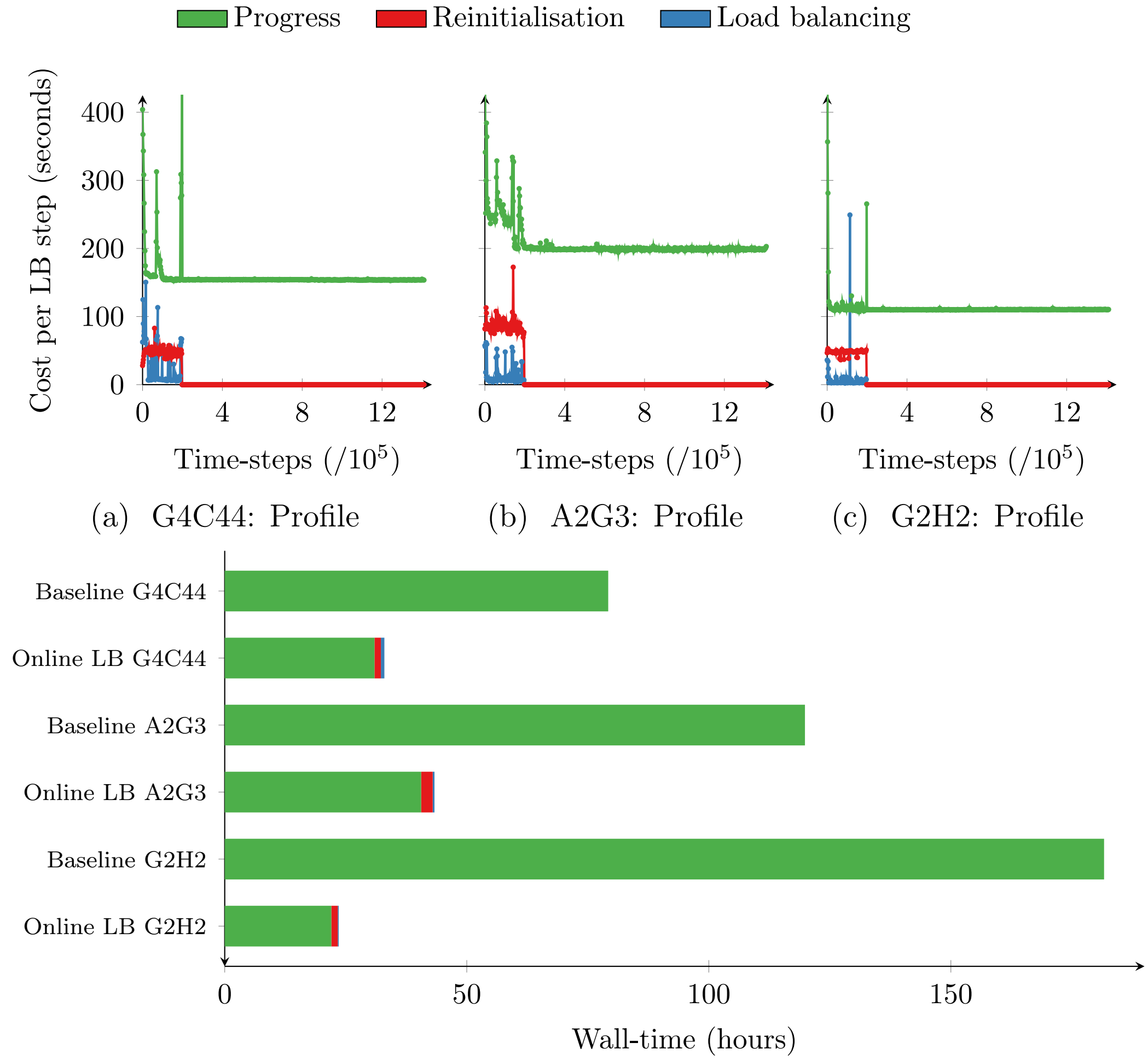

As a final test, the simulation was run with the \ac{rk45} stepper starting from $\pi^R$ initial partitioning.
Online load balancing was enabled at the start of the simulation. 
To allow a clean comparison of adaptive time-stepping results with fixed time-stepping results in \cref{sec:online-implementation}, \num{100} load balancing steps ($\sim 16.56$ flow passes over cylinder) were performed.
Consequently, the best candidate obtained from the initial random partitioning was used for the remainder of the simulation. 
The complete progress of the simulation, along with overheads resulting from diffusion-based repartitioning and system reinitialization, is given in \cref{fig:online-progress-rk45}. 

Relative to the full simulation run with baseline partitioning, the complete RK45 simulation and optimization time achieved an all-in speedup of $2.40\times$ on the G4C44 setup, $2.77\times$ on the A2G3 setup and $7.71\times$ on the G2H2 setup.
Out of the total simulation+optimization+reinitialization time, between $\sim 4.0\%$ and $\sim 5.6\%$ was spent on reinitialization and between $\sim 0.9\%$ and $\sim 2.2\%$ on optimization, across the three setups.
When considering the performance of the converged partitioning in comparison with the baseline, the corresponding speedups were $2.56\times$, $2.95\times$ and $8.25\times$, respectively.

\section{Discussion}
\label{sec:discussion}

The online load balancing strategy consistently improved simulation performance irrespective of initial partitioning, and outperformed traditionally used partitioners.
The strategy developed a cost from \ac{mpi} wait-time statistics, and intermittently performed locally adaptive diffusion-based repartitioning to reach to a performant partitioning. 
To aid the repartitioning, \ac{mpi} interface size was maintained with inlier-addition, and outlier-removal steps throughout the simulation, and to ensure contiguous partitions, island-removal steps were introduced.
These enhancements were tested on a random partitioning with an extremely high \acs{mpi} interface, resulting in contiguous partitioning.

When tested on the C3900 case with baseline equi-weights partitioning (both $\pi^M_o$ and $\pi^C$), performance of online diffusion-based repartitioning exceeded the manually tuned METIS partitioning within 10-20 load balancing iterations.
When comparing with homogeneous sum-of-parts baselines, the online load balancing with rank-shuffling achieved superscaling performance with the initial $\pi^M_o$ partitioning by $\sim 101\%$ in the G4C44 case, $\sim 116\%$ in the A2G3 case, and $\sim 119\%$ in the G2H2 case.
It may be noted that the converged partitioning after online load balancing performed similarly across multiple simulations, each partitioning was unique, suggesting that multiple optima may exist for a simulation. 
Additionally, the best results were obtained with the strategy diffusing elements freely across interfaces, without bias per element type or device type; preliminary tests with constrained or preferential diffusion using such a priori knowledge resulted in degraded performance and/or slower convergence.
For example, observing the best partitioning obtained in the A2G3 case suggests that the superior performance may be associated with allocating a larger fraction of tetrahedral elements to the better-performing A100 GPUs; but setting biased diffusion of tetrahedral elements to A100 GPUs and hexahedral elements to A40 GPUs did not result in superior performance or faster convergence. 
Similar observations surfaced for the G2H2 simulations. 
Further study is required to understand this complex interaction between per-rank element distributions and inter-rank interface distributions.

When replacing diffusion-based re-partitioning step with METIS or SCOTCH in the wait-time tuned online load balancing, the resulting performance of the partitioning was highly erratic, varying between $24\%-56\%$ in the G4C44 setup, $29\%-101\%$ in the A2G3 setup, and $27\%-118\%$ in the G2H2 setup relative to the targets.
Thus, both the partitioners did not provide high performance in a consistent manner, and exhibited broadly similar behaviour.
On the G2H2 setup in particular, both partitioners intermittently reached near-target performance, but sustained median efficiencies of only $\sim83\%$ and $\sim78\%$ respectively over the campaign, whereas diffusion held above target from the tenth balancing step onward.
The comparatively large performance variation of online load balancing with traditional partitioners suggests that repartitioning benefits from incremental changes to the existing partitioning while preserving useful aspects of the current interface structure.
The sensitivity to element counts, interface counts, and topology is implicitly embedded in the wait-time-based cost model.
This highlights that traditional one-shot partitioners cannot be used to replaced the diffusion-based repartitioner, and thus cannot be used to run load balancing in an online fashion for a complete simulation.

The complete simulation with online load balancing enabled performed more efficiently than the complete simulation with baseline partitioning.
Across the G4C44, A2G3 and G2H2 setups, overall time-to-solution speedup of $2.4 \times$, $2.8\times$ and  $7.7\times$ were obtained, respectively. 
This includes between $\sim 0.9\%$ and $\sim 2.2\%$ of total time spent on load balancing and between $\sim 4.0\%$ and $\sim 5.6\%$ on solver reinitialisation.

We note a key nuance of the present approach: neither the wait-time-based cost inference nor the diffusion-based element relocation is sufficient on its own to produce the best partitioning in isolation, whereas their combined online application consistently and reliably outperforms the prescribed performance targets.

As a final remark, we emphasize a key nuance of the proposed approach: the contribution of this work is the coupled online procedure of the wait-time based cost and the diffusion-based repartitioner, rather than either component in isolation.
Diffusion-based repartitioning applied offline from a weak initial state need not outperform METIS or SCOTCH, because an isolated relocation step can increase edge cut or worsen load imbalance before any runtime feedback is available to determine whether the new interface structure is beneficial.
Conversely, the wait-time-based cost model does not readily translate into reliable static weights for one-shot graph partitioners, because the measured signal reflects a coupled response of element type, interface topology, device characteristics, and overlapped communication.
A fuller understanding of this coupling remains for future work, with the present results demonstrating that robust heterogeneous load balancing arises from the sustained online interaction between runtime cost inference and incremental repartitioning.

\section{Conclusions}
\label{sec:conclusion}

An online load balancing method was developed for high-order flux reconstruction simulations on mixed unstructured meshes. 
The method infers a real-time cost from MPI wait-time statistics to determine target loading on each rank, agnostic to the devices bound to each rank, and uses diffusion-based repartitioning to incrementally relocate elements toward these targets.
Additional enhancements, including partition addition/removal, island removal, and rank shuffling, were defined; the robustness of the island-removal workflow was demonstrated from a random initial partitioning.
The approach was integrated into PyFR's task-graph execution of the compressible Navier--Stokes equations and applied to turbulent flow past a circular cylinder at $Re = 3900$ on a CPU+GPU setup, a mixed-GPU setup, and a Grace--Hopper superchip setup.
Online load balancing on these heterogeneous simulations achieved up to ${\sim}101\%$ of the homogeneous-reference target on the G4C44 setup, ${\sim}116\%$ on the A2G3 setup and ${\sim}119\%$ on the G2H2 setup, corresponding to $2.93\times$, $3.59\times$ and $6.65\times$ speedups in partitioning performance relative to the heterogeneous equi-weighted baselines.
All diffusion-based load balancing simulations outperformed partitioning obtained from traditionally used graph-based partitioners, METIS and SCOTCH.
Finally, online load balancing was implemented for the test case with \ac{rk45} and a PI controller over the complete simulation, yielding complete time-to-solution speedups of $2.40\times$ for the G4C44 setup, $2.77\times$ for the A2G3 setup and $7.71\times$ for the G2H2 setup relative to the baseline runtime.

These results show that robust heterogeneous load balancing is achieved not by wait-time inference alone or repartitioning alone, but by their sustained online interaction during the simulation. 

\section*{Acknowledgments}
\label{sec:ack}
All simulations performed in this paper used the Launch cluster (NSF award number 2232895) and the Grace cluster hosted by Texas A\&M University, and the Vista cluster hosted by UT Austin.
SM and FDW were partially supported by the Air Force Office of Scientific Research via grants FA9550-21-1-0190 (``Enabling next-generation heterogeneous computing for massively parallel high-order compressible CFD'') and FA9550-23-1-0232 (``Next Generation High-Order Methods for Multi-Physics Multi-Scale Problems'') under the direction of Dr. Fariba Fahroo. 
SM was also partially supported by the NSF award number 2112356. 
SA was supported by the Engineering and Physical Sciences Research Council (EPSRC) via grant number EP/W026686/1.

\appendix
\setcounter{table}{0}
\section{Cluster configuration and performance baselines}
\label{app:cluster-baselines}

All simulations performed on homogeneous setups across all clusters are documented in this appendix section to establish the baselines against which the efficiency of the heterogeneous simulations was evaluated.
\textsc{UCX/1.20.0} and \textsc{MPICH/4.3.2} were built by the authors from source: UCX was configured for CUDA-aware, GPU-direct RDMA transport, and MPICH was built against this UCX using \texttt{--with-device=ch4:ucx}.

Performance for the mesh with \num{25960790} solution points (196594 tetrahedra + 6000 pyramids + 150000 hexahedra at polynomial order 4) with $\mathcal{N} = 5$ field variables, and \ac{rk4} time-stepper ($O_{rk} = 4$ stages) was computed across $T_n = 2000$ time steps \citep{Mishra2024}.
The baselines on the Launch cluster were established by running on four GPU ranks with one GPU per rank, and 48 CPU ranks with 8 CPU cores per rank, as the simulation did not fit into device memory. 
Since this paper established that online diffusion re-partitioning performs better than the METIS and SCOTCH partitioners on PyFR, to establish peak achievable performance on the homogeneous simulations, the online diffusion re-partitioner was used.
All runs used two nodes \num{48} MPI ranks, with 8 CPU cores pinned per rank. On each node, the two available NVIDIA A30 GPUs were bound to the closest lowest rank (i.e. ranks 0, 12, 24, and 36). 
The baselines on the Grace cluster were run with one rank, one A100 GPU, and one A40 GPU.
Performance of all baseline simulations are tabulated in \cref{tab:baselines}.

\begin{table}[!htbp]
    \centering
    \begin{tabular}{cccc} \toprule
         \textbf{Devices}              & \textbf{Ranks} & \textbf{Bandwidth}  & \textbf{Performance} \\ \midrule
         $1\times$ A100 (Grace)        & 1              & \num{1555} GB/s     & \num{2.42} GDoF/s                \\ %
         $1\times$ A40 (Grace)         & 1              & \num{696}  GB/s     & \num{0.54} GDoF/s                \\ %
         $4\times$ A30 (Launch)        & 4              & \num{3732} GB/s     & \num{5.87} GDoF/s ($\pi^{best}$) \\ %
         $2\times$ Genoa 9654 (Launch) & 48             & \num{1843} GB/s     & \num{4.48} GDoF/s ($\pi^{best}$) \\ %
         $2\times$ Hopper GPU (Vista)  & 2              & \num{8000} GB/s     & \num{9.831} GDoF/s ($\pi^{best}$) \\ %
         $2\times$ Grace CPU (Vista)   & 2              & \num{1024} GB/s     & \num{1.301} GDoF/s ($\pi^{best}$) \\ %
    \end{tabular}
    \caption{Performance baselines for devices running the C3900 case}
    \label{tab:baselines}
\end{table}

\section*{Declaration of generative AI and AI-assisted technologies in the manuscript preparation process}
During the preparation of this work the authors used ChatGPT (OpenAI) and Claude (Anthropic) in order to develop code, generate plots and edit the text. After using these tools, the authors reviewed and edited the content as needed and take full responsibility for the content of the published article.

\bibliography{reference}

\end{document}